\documentclass[12pt]{article}

\usepackage[T1]{fontenc}
\usepackage{lmodern}

\usepackage{setspace}
\setdisplayskipstretch{1}

\usepackage[margin=1.25in]{geometry}

\usepackage[dvipsnames]{xcolor}
\usepackage{pdfpages}
\usepackage{float}
\usepackage{multirow}
\usepackage{caption}
\usepackage{subcaption}
\usepackage{epigraph}
\usepackage{titlesec}

\titleformat{\section}
  {\normalfont\large\bfseries}{\thesection}{1em}{}
\titleformat{\subsection}
  {\normalfont\normalsize\bfseries}{\thesubsection}{1em}{}

\usepackage{mathtools}
\usepackage{amssymb}
\usepackage{amsthm}
\usepackage{amsfonts}
\usepackage{aliascnt}
\usepackage{accents}
\usepackage{dutchcal}
\usepackage{bbm}
\makeatletter
\DeclareFontEncoding{LS2}{}{\noaccents@}
\DeclareFontSubstitution{LS2}{libertinust1mathex}{m}{n}
\DeclareSymbolFont{uprightintegrals}{LS2}{libertinust1mathex}{m}{n}
\DeclareMathSymbol{\upintop}{\mathop}{uprightintegrals}{"7E}
\renewcommand{\int}{\DOTSI\upintop\ilimits@}
\makeatother

\usepackage{enumitem}
\usepackage{sgame}
\usepackage{tikz}
\usepackage{tikz-cd}
\usetikzlibrary{calc,shapes,arrows}
\usepackage{tcolorbox}
\usepackage{listings}
\usepackage[normalem]{ulem}

\usepackage[round]{natbib}
\setlist[enumerate]{label=\textnormal{(\roman*)},itemsep=3pt,topsep=5pt}

\newtheorem{theorem}{Theorem}[section]

\newaliascnt{proposition}{theorem}
\newtheorem{proposition}[proposition]{Proposition}
\aliascntresetthe{proposition}

\newaliascnt{lemma}{theorem}
\newtheorem{lemma}[lemma]{Lemma}
\aliascntresetthe{lemma}

\newaliascnt{corollary}{theorem}
\newtheorem{corollary}[corollary]{Corollary}
\aliascntresetthe{corollary}

\newaliascnt{claim}{theorem}
\newtheorem{claim}[claim]{Claim}
\aliascntresetthe{claim}

\theoremstyle{definition}

\newaliascnt{definition}{theorem}
\newtheorem{definition}[definition]{Definition}
\aliascntresetthe{definition}

\newaliascnt{example}{theorem}
\newtheorem{example}[example]{Example}
\aliascntresetthe{example}

\newaliascnt{assumption}{theorem}

\aliascntresetthe{assumption}

\newaliascnt{condition}{theorem}

\aliascntresetthe{condition}

\newaliascnt{question}{theorem}

\aliascntresetthe{question}

\newaliascnt{remark}{theorem}

\aliascntresetthe{remark}

\newaliascnt{remarks}{theorem}

\aliascntresetthe{remarks}

\newaliascnt{aside}{theorem}

\aliascntresetthe{aside}

\newaliascnt{note}{theorem}

\aliascntresetthe{note}

\usepackage{thmtools}
\usepackage{thm-restate}

\usepackage{hyperref}

\hypersetup{
    colorlinks=true,
    linkcolor=OrangeRed,
    filecolor=Thistle,
    urlcolor=Thistle,
    citecolor=Thistle,
}

\usepackage[nameinlink]{cleveref}

\makeatletter
\@for\geometry@alias:=proposition,lemma,corollary,claim,definition,example,assumption,condition,question,remark,remarks,aside,note\do{%
  \expandafter\def\csname theH\geometry@alias\endcsname{\theHtheorem}%
}
\makeatother

\crefname{theorem}{theorem}{theorems}
\Crefname{theorem}{Theorem}{Theorems}
\crefname{proposition}{proposition}{propositions}
\Crefname{proposition}{Proposition}{Propositions}
\crefname{lemma}{lemma}{lemmas}
\Crefname{lemma}{Lemma}{Lemmas}
\crefname{corollary}{corollary}{corollaries}
\Crefname{corollary}{Corollary}{Corollaries}
\crefname{claim}{claim}{claims}
\Crefname{claim}{Claim}{Claims}
\crefname{definition}{definition}{definitions}
\Crefname{definition}{Definition}{Definitions}
\crefname{example}{example}{examples}
\Crefname{example}{Example}{Examples}
\crefname{assumption}{assumption}{assumptions}
\Crefname{assumption}{Assumption}{Assumptions}
\crefname{axiom}{axiom}{axioms}
\Crefname{axiom}{Axiom}{Axioms}

\makeatletter
\let\cref@old@isrefconsecutive\cref@isrefconsecutive
\def\cref@isrefconsecutive#1#2{%
  \begingroup
    \def\cref@assumptiontype{assumption}%
    \cref@gettype{#1}{\cref@typea}%
    \ifx\cref@typea\cref@assumptiontype
      \endgroup
      \@cref@refconsecutivefalse
    \else
      \endgroup
      \cref@old@isrefconsecutive{#1}{#2}%
    \fi
}
\makeatother

\crefname{condition}{condition}{conditions}
\Crefname{condition}{Condition}{Conditions}
\crefname{question}{question}{questions}
\Crefname{question}{Question}{Questions}
\crefname{remark}{remark}{remarks}
\Crefname{remark}{Remark}{Remarks}
\crefname{remarks}{remarks}{remarks}
\Crefname{remarks}{Remarks}{Remarks}
\crefname{aside}{aside}{asides}
\Crefname{aside}{Aside}{Asides}
\crefname{note}{note}{notes}
\Crefname{note}{Note}{Notes}
\crefname{appendix}{appendix}{appendices}
\Crefname{appendix}{Appendix}{Appendices}

\newcommand{\secref}[1]{\hyperref[#1]{\S\ref*{#1}}}
\newcommand{\conditionref}[1]{\hyperref[#1]{\textcolor{Blue}{\textnormal{\ref*{#1}}}}}
\newcommand{\Conditionref}[1]{\hyperref[#1]{\textcolor{Blue}{\textnormal{\ref*{#1}}}}}

\definecolor{backcolour}{rgb}{0.63,0.79,0.95}
\lstdefinestyle{mystyle}{
  backgroundcolor=\color{backcolour},
  basicstyle=\ttfamily\footnotesize,
  breakatwhitespace=false,
  breaklines=true,
  captionpos=b,
  keepspaces=true,
  numbers=left,
  numbersep=5pt,
  showspaces=false,
  showstringspaces=false,
  showtabs=false,
  tabsize=2
}


\definecolor{editcolor}{rgb}{0.70,0.10,0.10}

\definecolor{extcolor}{rgb}{0.00,0.42,0.22}

\begin{document}
\title{Inverse Comparative Statics}
\author{Mark Whitmeyer\thanks{For KS.}}
\date{\today}
\maketitle

\begin{abstract}
An agent takes an action from a linearly ordered set, evaluating uncertainty by a functional that is monotone in certain payoffs. I \textit{assume} various classical comparative statics patterns--e.g. for payoffs with increasing differences, optimal actions increase in first-order stochastic dominance--and show that they impose significant further structure on preferences.
\end{abstract}

\section{Introduction}\label{sec:introduction}

A central part of modeling in economics is comparative statics. When parameters change, how do the predictions? The abstract literature on comparative statics unifies such potentially disparate findings, identifying and deriving fundamental patterns. In these works, agents' preferences are assumed. Here, instead, I assume various standard systematic predictions and ask what these imply about agents' preferences and, in particular, how they evaluate uncertainty.

I start with monotone decision problems, in which a single decision-maker (DM) chooses an action from a finite chain. I assume only that her preferences over uncertainty can be represented by a function \(V\) on distributions over payoffs that is continuous\footnote{I make this notion precise in \secref{sec:environment}.} and strictly increasing in sure payoffs. When the DM maximizes her expected payoff, two fundamental patterns are that (i) increasing differences of the payoffs plus first-order stochastic dominance (FOSD) shifts in uncertainty over states and (ii) single crossing of payoffs plus monotone likelihood ratio (MLR) shifts both lead to higher optimal actions.

In my first two theorems, I characterize the preferences under which each of these patterns obtains in every such decision problem. The first necessitates that \(V\) be a strictly increasing transformation of the expected payoff. The second still requires that preferences have a representation that is linear in probabilities but allows for arbitrary continuous strictly increasing transformations of the payoffs within the expectation.\footnote{Strictly increasing transformations preserve single crossing but not always increasing differences.}

I then turn my attention to games. Now, the prediction I assume is simply that a pure-strategy equilibrium exists. Suppose the players share a common prior over states and that, in every state, each player's payoff has increasing differences in her own action and her opponents' actions. I show that every such game has a pure-strategy equilibrium if and only if every player maximizes her expected payoff. Moreover, if even one player departs from this criterion, I can construct a game with strict increasing differences and a unique pure-strategy equilibrium in every state, yet no pure-strategy equilibrium when the players face uncertainty about the state.

Alternatively, suppose that each player's payoff depends only on her own action and her idiosyncratic state, the distribution of which depends on her opponents' actions. Suppose further that as her opponents increase their actions, the distribution of her state increases. If this increase is of the FOSD variety and her payoff has increasing differences in her action and her state, I recover my first characterization from pure-strategy equilibrium existence alone. When the improvement is MLR and her payoff has single crossing, I recover my second.

\begin{example}\label{ex:cara}
Two states are equally likely. player 1 evaluates a payoff distribution $F$ by the constant-absolute-risk-aversion (CARA) certainty equivalent $V_1(F)=-\log\int \mathrm{e}^{-x} dF(x)$, and player 2 strictly prefers larger sure payoffs to smaller ones (normalized so that $V_2(\delta_x)=x$ for every sure payoff $x$). Each player chooses from $\{0,1\}$. Write $a$ for player 1's action and $b$ for player 2's. player 2 receives the sure payoff $b(2a-1)$. 

The players' payoffs in the two states are
\[
\begin{array}{c|cc}
\text{State 1}&b=0&b=1\\ \hline
a=0&(0,0)&(-2,-1)\\
a=1&(-\tfrac12,0)&(-2.49,1)
\end{array}
\qquad \qquad
\begin{array}{c|cc}
\text{State 2}&b=0&b=1\\ \hline
a=0&(0,0)&(0,-1)\\
a=1&(2,0)&(2.01,1)
\end{array}
\]

In each state both players have strict increasing differences. Yet, given their evaluations, there is no pure-strategy equilibrium. Indeed, their evaluated payoffs are approximately
\[
\begin{array}{c|cc}
&b=0&b=1\\ \hline
a=0&(0,0)&(-1.434,-1)\\
a=1&(0.114,0)&(-1.808,1)
\end{array}
\]
In contrast, the players' expected payoffs are
\[
\begin{array}{c|cc}
&b=0&b=1\\ \hline
a=0&(0,0)&(-1,-1)\\
a=1&(0.75,0)&(-0.24,1)
\end{array}
\]
so that if both maximize their expected payoffs, $(1,1)$ is a pure-strategy equilibrium.
\end{example}

Notice that in \Cref{ex:cara}, although player 1's preferred action depends on the state, she prefers the second state to the first regardless of either player's action. More generally, suppose that for each player there is an ordering of the states under which her payoff is increasing at every action profile. Different players may rank the states differently.

My third family of exercises is to consider games and decision problems with such a common ranking of states. Here, I require only continuity in payoffs holding the probabilities of the states fixed. I find that pure-strategy equilibrium existence in every such game with statewise increasing differences\footnote{In each state, payoffs have increasing differences (with opponents' actions as the parameter).} characterizes \citet{Yaari1987}'s dual representation. Weakening statewise increasing differences to statewise single crossing further requires that each player rank payoff distributions according to some quantile. I also obtain both characterizations by asking when a DM's optimal actions increase with a parameter that affects her payoffs in each state (holding the distribution over states fixed).

Fourth, I investigate independent bonuses. Recall that in \Cref{ex:cara}, the common loss of $2$ occurs precisely in the state in which action $1$ already yields player 1 a lower payoff than action $0$. Suppose, instead, that when player 2 chooses $1$, an independent toss of a fair coin determines whether player 1 incurs this loss. Since adding the same independent risk to both actions changes their CARA certainty equivalents by the same amount, player 1 now always chooses $1$ and $(1,1)$ is the unique pure-strategy equilibrium.

Suppose a DM receives an independent nonnegative random bonus, whose distribution increases in FOSD with her action. When must the introduction of such bonuses increase the DM's optimal actions? I show that this holds for every decision problem and every such collection of bonuses if and only if the DM's certainty equivalent is a fixed average of CARA certainty equivalents. Again, I obtain an analogous characterization via pure-strategy equilibrium existence.

Fifth, I consider changes in dependence. Suppose the state is a pair of real numbers $(x_1,x_2)$ and that the difference in payoffs between a higher and a lower action is increasing in each coordinate and supermodular in $(x_1,x_2)$. I reveal that requiring optimal actions to increase with every increase in dependence again forces the DM to maximize her expected payoff.

Finally, what does the minimax theorem imply about preferences? Take a finite two-player zero-sum game in which each action profile yields a distribution over payoffs. The players' mixed strategies induce a mixture of these distributions. One player maximizes and the other minimizes \(V\) of this mixture. I reveal that \(\min \max = \max \min\) holds for every such game if and only if \(V\) satisfies weak betweenness, i.e., the DM ranks any mixture of two payoff distributions weakly between the two.

\paragraph{Relation to existing results.} \citet{Topkis1978} and \citet{MilgromShannon1994} provide the classical forward results, and \citet{Athey2002} extends the analysis to expected utility under uncertainty.\footnote{Also under expected utility, \citet[Theorem~1]{OrmistonSchlee1992} characterize the restrictions on a fixed utility function under which first- and second-order stochastic-dominance shifts move optimal actions in a specified direction. \citet[Theorem~2]{OrmistonSchlee1993} characterize the corresponding restriction for monotone-likelihood-ratio shifts.} I fix the restrictions on payoff functions and characterize the ways agents evaluate uncertainty that preserve the prediction throughout the resulting class of decision problems. Closer still is \citet{OrmistonSchlee1999}, who distinguish specified models of uncertainty through predictions that one class preserves and another can violate and also characterize restrictions on a fixed payoff function by varying how agents evaluate uncertainty.\footnote{\citet{Machina1989} studies comparative statics under smooth non-expected utility, and \citet{Schlee1994} studies when the MLR and comparative-risk-aversion predictions derived under expected utility survive under non-expected utility. \citet{RaymondSong2026} provide sufficient conditions for monotone responses to changes in the distribution over states and in action-dependent outcomes.}

I make use of lots of existing apparatuses. In \Cref{rank:dual-choice} and \Cref{prop:dual-eq}, I use the correspondence principle of \citet{Quiggin1991}. In the proofs of \Cref{rank:quantile-choice} and \Cref{prop:quant-eq}, I use \citet{Schlee1999Chapter}'s observation that averaging preserves statewise increasing differences but can overturn statewise single crossing. The necessity direction of \Cref{core:thm-mlr} applies the mixture-space theorem of \citet{HersteinMilnor1953}, and the representation step in the proof of \Cref{rank:dual-choice} is the finite-state integral representation of \citet{Schmeidler1986}, which underlies the dual theory of \citet{Yaari1987}. The quantile representations in \Cref{rank:quantile-choice} and \Cref{prop:quant-eq} have established axiomatic foundations.\footnote{See, among others, \citet{Chambers2007}, \citet{Rostek2010}, and \citet{FadinaLiuWang2023}.} In the proofs of \Cref{ind:bonus} and \Cref{prop:eq}, I apply the representation of monotone additive statistics by \citet{MPST2024} after deriving its hypotheses from the respective comparative-statics and equilibrium requirements.\footnote{\citet{SandomirskiyEtAl2026} derive monotone additive statistics from bracketing and monotonicity axioms on game solution concepts.}

\citet{AzrieliTeper2011} characterize uncertainty aversion through equilibrium existence in games with incomplete information. In \Cref{core:thm-id-equilibrium} and \Cref{prop:dual-eq,prop:quant-eq}, I instead require pure-strategy equilibrium existence only for games satisfying my order restrictions. In proving \Cref{dep:main}, I use \citet[Theorem~3.1]{PuccettiWang2015} to compare risks that exactly offset one another with other ways of combining the same marginal risks, which comparison yields neutrality toward full insurance.\footnote{\citet[Proposition~2]{MaccheroniEtAl2025} also relates neutrality toward full insurance to evaluation by taking expectations.}

\section{Monotone decisions}\label{sec:environment}

A decision maker (DM) chooses an action $a$ from a nonempty finite chain $A$ without observing a state $s$. The state has distribution $P$ on a finite set $S$, and action $a$ yields payoff $u(a,s)$. The DM evaluates the resulting distribution over payoffs $F$ by $V(F)$, and I call $V$ her \emph{evaluator}. Let $\mathcal P_f(\mathbf{R})$ denote the finitely supported probability distributions on $\mathbf{R}$, so that $V\colon \mathcal P_f(\mathbf{R})\to\mathbf{R}$. For a payoff $f\colon S\to\mathbf{R}$, write $\mathcal L_P(f)$ for its distribution under $P$ and $V_P(f)\coloneqq V(\mathcal L_P(f))$. Also write $\mathcal L(X)$ for the law of a random variable (\textit{risk}) $X$, $\delta_c$ for the law concentrated at $c$ (i.e., the point mass on \(c\)), and $F+c$ for the law of $X+c$ when $X\sim F$. A mixture $\alpha F+(1-\alpha)G$ randomizes between laws \(F\) and \(G\).

Unless I state otherwise, \(V\) satisfies two regularity conditions:\footnote{Provided these hold, equivalently, the DM has a complete and transitive preference over finitely supported payoff lotteries that strictly ranks sure payoffs and whose upper and lower contour sets are weakly closed on every bounded interval of payoffs.}
\begin{enumerate}[nosep,noitemsep]
\item \(V\) \textit{strictly ranks constants}: \(c\mapsto V(\delta_c)\) is strictly increasing.
\item \(V\) is \textit{continuous}: \(V(F_k)\to V(F)\) whenever \(F_k\rightarrow_{\mathrm{w}} F\),\footnote{This denotes weak convergence of measures.} all distributions have support in one bounded interval, and \(F_k,F\in\mathcal P_f(\mathbf{R})\).
\end{enumerate}
Some results require only \emph{payoff continuity} of \(V\): for each finite probability vector $p=(p_1,\ldots,p_m)$, the function $(x_1,\ldots,x_m)\mapsto V(\sum_{j=1}^m p_j\delta_{x_j})$ is continuous.

\begin{definition}
For nonempty subsets of a chain \(B\) and \(C\), \(C\) dominates \(B\) in the \emph{strong set order}, \(B\le_s C\), if \(\min\{b,c\}\in B\) and \(\max\{b,c\}\in C\) for every \(b\in B\), \(c\in C\).\end{definition}

\begin{definition}\label{def:increasing-differences}
Let $A$ be a chain and $T$ a partially ordered set. A function $u\colon A\times T\to\mathbf{R}$ has \emph{increasing differences} if \(u(b,t')-u(a,t')\ge u(b,t)-u(a,t)\) whenever \(a<b\) and \(t\le t'\). It has \emph{strict increasing differences} if \(u(b,t')-u(a,t')>u(b,t)-u(a,t)\) whenever \(a<b\) and \(t<t'\).
\end{definition}

\begin{definition}\label{def:single-crossing}
Let $A$ be a chain and $T$ a partially ordered set. A function $u\colon A\times T\to\mathbf{R}$ has \emph{single crossing} if \(u(b,t)\ge (>)u(a,t)\) implies \(u(b,t')\ge (>)u(a,t')\) whenever \(a<b\) and \(t\le t'\).
\end{definition}

For $u\colon A\times T\times S\to\mathbf{R}$, either property holds \emph{statewise} if $u(\cdot,\cdot,s)$ has that property for every $s\in S$.

For distributions on a finite partially ordered set $S$, \(P\preceq_{\mathrm{FOSD}}Q\) means that \(\int f dP\le\int f dQ\) for every increasing \(f\). If $S$ is a chain, \(P\preceq_{\mathrm{MLR}}Q\) means that \(P(s)Q(t)\ge P(t)Q(s)\) for every \(s<t\). I define the increasing-concave and increasing-convex orders by integration against increasing concave and increasing convex functions. A functional \(V\) \textit{respects an order} \(\preceq\) on \(\mathcal P_f(\mathbf R)\) if \(F\preceq G\) implies \(V(F)\le V(G)\).

For a payoff function $u\colon A\times S\to\mathbf{R}$ and a probability $P$ on $S$, write
\[B_V(u,P)\coloneqq\operatorname*{arg max}_{a\in A} V\left(\mathcal L_P(u(a,\cdot))\right).\]

\begin{theorem}\label{core:thm-fosd}
For a functional $V\colon \mathcal P_f(\mathbf{R})\to\mathbf{R}$, the following are equivalent.
\begin{enumerate}[nosep,noitemsep]
\item\label{cond:fosd-i} For every pair of finite chains $A,S$, every $u$ with increasing differences, and every $P\preceq_{\mathrm{FOSD}}Q$, \(B_V(u,P)\le_s B_V(u,Q)\).
\item\label{cond:fosd-ii} Either $V$ is constant, or there is a strictly increasing function $\phi\colon \mathbf{R}\to\mathbf{R}$ such that \(V(F)=\phi\left(\int z dF(z)\right)\) for every \(F\in\mathcal P_f(\mathbf{R})\).
\end{enumerate}
Under these equivalent conditions, if $V$ is continuous and strictly ranks constants, there is a strictly increasing continuous function $\phi\colon \mathbf{R}\to\mathbf{R}$ such that \(V(F)=\phi\left(\int z dF(z)\right)\) for every \(F\in\mathcal P_f(\mathbf{R})\).
\end{theorem}
The equivalence continues to hold if, in \conditionref{cond:fosd-i}, $S$ ranges over all finite partially ordered sets. \conditionref{cond:fosd-ii} \(\implies\) \conditionref{cond:fosd-i} is classical. The main force behind \conditionref{cond:fosd-i} \(\implies\) \conditionref{cond:fosd-ii} is that adding the same random variable to two actions cannot change their ranking. Take finite random variables \(X,Y,H\) on a common probability space, order the states by \(Y-X\), and duplicate each state. In the first copy, the actions yield \(X\) and \(Y\); and in the second, they yield \(X+H\) and \(Y+H\). Moving probability from each first copy to its second copy is an FOSD increase in the distribution over states, while the difference in payoffs between the actions remains \(Y-X\) and increases across the ordered states. \conditionref{cond:fosd-i} says that the ranking must be preserved after adding \(H\). And mimicking this argument with \(-H\) instead, I conclude that, unless \(V\) is constant, the DM's certainty equivalent is additive in risks.

Furthermore, the certainty equivalent of every risk lies between its smallest and largest realizations. Together with additivity of the certainty equivalent, these bounds imply that a payoff equal to one when an event occurs and zero otherwise has certainty equivalent equal to the probability of that event. Accordingly, the certainty equivalent of every risk equals its mean, so \(V\) is a strictly increasing transformation of the expected payoff. See \Cref{app:thm-fosd}.

I next use a stronger order on the distributions over states and a weaker restriction on the differences in payoffs.

\begin{theorem}\label{core:thm-mlr}
Suppose $V$ is continuous and strictly ranks constants. The following are equivalent.
\begin{enumerate}[nosep,noitemsep]
\item\label{cond:mlr-i} For every pair of finite chains $A,S$, every $u$ with single crossing, and every $P\preceq_{\mathrm{MLR}}Q$, \(B_V(u,P)\le_s B_V(u,Q)\).
\item\label{cond:mlr-ii} There are continuous strictly increasing functions $h\colon \mathbf{R}\to\mathbf{R}$ and $\phi\colon h(\mathbf{R})\to\mathbf{R}$ such that \(V(F)=\phi\left(\int h(z) dF(z)\right)\) for every \(F\in\mathcal P_f(\mathbf{R})\).
\end{enumerate}
\end{theorem}

As in the previous result, \conditionref{cond:mlr-i} \(\implies\) \conditionref{cond:mlr-ii} is what needs proving, but now the relevant operation is common mixing (mixing both payoff laws with the same third law in the same proportions) rather than common addition. As before, \conditionref{cond:mlr-i} first forces \(V\) to respect FOSD. It also prevents a strict ranking from reversing when both payoff laws are mixed with the same third law. Otherwise, order the original states by the difference in payoffs between the two actions and append higher states that generate the third law for both actions, apart from an arbitrarily small advantage for the higher action. Moving probability to those states is an MLR increase, and the difference in payoffs retains single crossing, but the optimal action falls, contradicting \conditionref{cond:mlr-i}. Payoff continuity of \(V\) turns this no-reversal restriction into preservation of indifference under common mixtures, which makes the evaluator linear in probabilities up to a strictly increasing transformation. Consequently, unlike \Cref{core:thm-fosd}, which requires \(V\) to rank payoff laws by expected payoffs, \Cref{core:thm-mlr} allows a monotone transformation of payoffs before they are averaged. See \Cref{app:thm-mlr}.

Both $V(F)=\min\operatorname{supp}F$ and $V(F)=\max\operatorname{supp}F$ satisfy \conditionref{cond:mlr-i} of \Cref{core:thm-mlr}.\footnote{Let \(P\preceq_{\mathrm{MLR}}Q\), \(a<b\), and \(d=u(b,\cdot)-u(a,\cdot)\). Since \(P\preceq_{\mathrm{MLR}}Q\), \(P(t)Q(s)\ge P(s)Q(t)\) whenever \(t<s\). Hence, if \(t\in\operatorname{supp}Q\), \(s\in\operatorname{supp}P\), and \(t<s\), the right-hand side is strictly positive, so \(t\in\operatorname{supp}P\) and \(s\in\operatorname{supp}Q\). Suppose \(\min_{\operatorname{supp}P}u(b,\cdot)\ge\min_{\operatorname{supp}P}u(a,\cdot)\), let \(t\) minimize \(u(b,\cdot)\) on \(\operatorname{supp}Q\), and let \(s\) minimize \(u(a,\cdot)\) on \(\operatorname{supp}P\). If \(d(t)\ge0\), then \(\min_{\operatorname{supp}Q}u(a,\cdot)\le u(a,t)\le u(b,t)\). If \(d(t)<0\), single crossing makes \(d\) negative below \(t\), while \(d(s)\ge0\), so \(s>t\). Hence, \(t\in\operatorname{supp}P\) and \(s\in\operatorname{supp}Q\), and \(u(b,t)\ge\min_{\operatorname{supp}P}u(b,\cdot)\ge u(a,s)\ge\min_{\operatorname{supp}Q}u(a,\cdot)\). In both cases, \(\min_{\operatorname{supp}Q}u(b,\cdot)\ge\min_{\operatorname{supp}Q}u(a,\cdot)\). Likewise, \textit{mutatis mutandis}, for the other cases.} Moreover, both are payoff-continuous and strictly rank constants, but neither is continuous. Every $V$ of the form in \conditionref{cond:mlr-ii} is continuous, so neither has the representation in \conditionref{cond:mlr-ii}, and continuity cannot be replaced by payoff continuity in \Cref{core:thm-mlr}.

\section{Pure-strategy equilibrium existence}\label{core:sec-equilibrium}

There are $n\ge2$ players. In each game, player $i$ chooses an action from a finite chain $A_i$ and has evaluator \(V_i\). I order opponents' action profiles coordinatewise. At profile $a$, player $i$'s payoff has law $F_i(a)\in\mathcal P_f(\mathbf{R})$, and I write $U_i(a)=V_i(F_i(a))$.

First consider a basic game of incomplete information, in which the players share a common prior \(P\) over a finite set of states $S$. Player $i$ receives $u_i(a,s)$, so $F_i(a)=\mathcal L_P(u_i(a,\cdot))$. A game has statewise increasing differences if for each player $i$ it has increasing differences with $a_i$ as the action and $a_{-i}$ as the parameter.

\begin{theorem}\label{core:thm-id-equilibrium}
Suppose only that \(c\mapsto V_i(\delta_c)\) is continuous and strictly increasing for each player $i$. The following are equivalent.
\begin{enumerate}[nosep,noitemsep]
\item\label{cond:id-equilibrium-i} Every game with statewise increasing differences has a pure-strategy equilibrium.
\item\label{cond:id-equilibrium-ii} For every player $i$, there is a continuous strictly increasing $\phi_i$ such that \(V_i(F)=\phi_i\left(\int z dF(z)\right)\).
\end{enumerate}
\end{theorem}
As in the proof of \Cref{core:thm-fosd}, I first show that every risk has a certainty equivalent and then that the certainty equivalent is additive in risks. If player \(i\) does not rank payoff laws by their expected payoffs, I can choose her payoffs so that she chooses \(a=1\) when another player chooses \(b=0\) and \(a=0\) when that player chooses \(b=1\). The other player always chooses \(b=a\), so their best responses never coincide. I also ensure in the construction that both players' payoffs have strict increasing differences in every state and that the complete-information game in any fixed state has a unique pure-strategy equilibrium. As a result, an evaluator outside the expected-payoff form can overturn the complementarities present in every state and destroy pure-strategy equilibrium. See \Cref{app:thm-id-equilibrium}. \Cref{ex:cara} exemplifies this phenomenon.

Now write \(S = \times_i S_i\) (with each \(S_i\) a finite chain), and suppose each player \(i\) has a payoff function $g_i\colon A_i\times S_i\to\mathbf{R}$. Moreover, the distribution over idiosyncratic states \(S_i\) faced by each player \(i\) depends on the profile of actions played by others. That is, given \(a_{-i}\), a player's idiosyncratic state is distributed according to $P_i(\cdot\mid a_{-i})$ on \(S_i\), and so player \(i\)'s payoff law is \(F_i(a)=\mathcal L_{P_i(\cdot\mid a_{-i})}\left(g_i(a_i,\cdot)\right)\). Call such a game a game with \textit{endogenous idiosyncratic states}. Such a game satisfies the \emph{MLR condition} if, for every player \(i\), \(g_i\) has single crossing in \((a_i,s_i)\) and
\[ a_{-i}\le b_{-i} \qquad \implies \qquad P_i(\cdot\mid a_{-i})\preceq_{\mathrm{MLR}}P_i(\cdot\mid b_{-i}).\]
Alternatively, a game with endogenous idiosyncratic states satisfies the \emph{FOSD condition} if, for every player \(i\), \(g_i\) has increasing differences in $(a_i,s_i)$ and
\[ a_{-i}\le b_{-i} \qquad \implies \qquad P_i(\cdot\mid a_{-i})\preceq_{\mathrm{FOSD}}P_i(\cdot\mid b_{-i}).\]

\begin{proposition}\label{prop:mlr-eq}
Consider games with endogenous idiosyncratic states.
\begin{enumerate}[nosep,noitemsep]
\item\label{cond:mlr-eq-i} Assume each $V_i$ is continuous and strictly ranks constants. Every such game that satisfies the MLR condition has a pure-strategy equilibrium if and only if for each \(i\), there are continuous strictly increasing functions $h_i\colon \mathbf{R}\to\mathbf{R}$ and $\phi_i\colon h_i(\mathbf{R})\to\mathbf{R}$ such that \(V_i(F)=\phi_i\left(\int h_i(z) dF(z)\right)\) for every \(F\in\mathcal P_f(\mathbf{R})\).
\item\label{cond:mlr-eq-ii} Assume only that \(c\mapsto V_i(\delta_c)\) is continuous and strictly increasing for each player $i$. Every such game that satisfies the FOSD condition has a pure-strategy equilibrium if and only if for each $i$, there is a continuous strictly increasing $\phi_i$ such that \(V_i(F)=\phi_i\left(\int z dF(z)\right)\).
\end{enumerate}
\end{proposition}

In this proposition I transform the two preceding comparative-statics characterizations into equilibrium characterizations. Under either condition, a rise in opponents' actions shifts the distribution of player \(i\)'s idiosyncratic state upward in the relevant order, so, given the corresponding representation, \Cref{core:thm-mlr,core:thm-fosd} imply that her best responses can only rise. Since this holds for every player, a pure-strategy equilibrium exists.

For necessity, if some \(V_i\) lacks the representation in \Cref{core:thm-mlr}, the construction from that theorem produces an MLR increase in the distribution of player \(i\)'s state inducing her to switch from the higher action to the lower action. Let another player's action determine which distribution she faces, and choose the other player's sure payoff so that she always matches player \(i\)'s action. Their best responses never coincide. Under the FOSD condition, the proof starts from the no-equilibrium construction in \Cref{core:thm-id-equilibrium}, treats the other player's action as part of player \(i\)'s idiosyncratic state, and orders those states by how much they favor the higher action. A higher action by the other player then shifts player \(i\)'s state distribution upward in FOSD without changing any payoff law, so the game still has no pure-strategy equilibrium. See \Cref{app:mlr-equilibrium}.

\section{A weaker form of continuity in games and decisions}\label{rank:section}

\begin{definition}\label{rank:common-ranking}
A finite family of payoff functions $(f_d)_{d\in D}$ on a finite set of states $S$ has a \emph{common state ranking} if there is a linear order on $S$ under which every $f_d$ is increasing.
\end{definition}

Let $A,T$ be finite chains, let $S$ be a finite set of states, let $p$ assign strictly positive probability to every state, and let $u\colon A\times T\times S\to\mathbf{R}$. For decision problems, apply \Cref{rank:common-ranking} to the family $(u(a,t,\cdot))_{(a,t)\in A\times T}$. Write $B_V(t)\coloneqq B_V(u(\cdot,t,\cdot),p)$. I consider all such decision problems, allowing $A,T,S$, and $p$ to vary. In games of incomplete information as in \secref{core:sec-equilibrium}, I likewise allow the players' finite action chains, the finite set of states, and the common prior to vary.

A \emph{distortion} is an increasing function $w\colon [0,1]\to[0,1]$ with $w(0)=0$ and $w(1)=1$. For a finite law $F$ with distinct support points $z_1<\cdots<z_m$, define \citet{Yaari1987}'s dual utility:\footnote{With a common ranking over states, \citet{Quiggin1991} expresses dual utility as a weighted average of state payoffs, with weights independent of the action and parameter; see also \citet[proof of Lemma~2.1]{OrmistonSchlee1999}.}
\begin{equation}\label{rank:dual} C_w(F)=z_1+\sum_{k=2}^m(z_k-z_{k-1}) w\left(F([z_k,\infty))\right).\end{equation}

\begin{theorem}
\label{rank:dual-choice}
Let $V$ be payoff-continuous and strictly rank constants. The following are equivalent.
\begin{enumerate}[nosep,noitemsep]
\item\label{cond:dual-choice-i} For every \(u\) with a common state ranking and statewise increasing differences, $B_V(t)\le_s B_V(t')$ whenever $t<t'$.
\item\label{cond:dual-choice-ii} There are a distortion $w$ and a continuous strictly increasing function $\phi\colon \mathbf{R}\to\mathbf{R}$ such that $V(F)=\phi(C_w(F))$ for every finite law $F$.
\end{enumerate}
Under these equivalent conditions, $V$ is continuous if and only if $w$ is continuous.
\end{theorem}
For necessity, if \(V\) does not have a dual representation, I construct a two-action decision problem with two parameter values in which all payoffs share a common ranking of states and the higher parameter makes the higher action more attractive in every state, but the DM chooses the higher action at the lower parameter and the lower action at the higher parameter, contradicting \conditionref{cond:dual-choice-i}. The common ranking of states also explains the resulting representation: starting from its lowest payoff, every such payoff can be written as a sequence of increases received in a state and every higher state, with each increase being weighted according only to the probability of receiving it. The distortion \(w\) captures these weights, yielding the dual form it must take. Unlike \Cref{core:thm-fosd}, the common-state-ranking restriction does not force the weight on an event to equal its probability.\footnote{In fact, if in \Cref{core:thm-fosd} I additionally require each action's payoff to be increasing in the state, every $V$ satisfying \conditionref{cond:dual-choice-ii} suffices. Indeed, given $P\preceq_{\mathrm{FOSD}}Q$, choose increasing random variables $X\sim P$ and $Y\sim Q$ on a common finite chain with $X\le Y$. Taking $u(a,X)$ and $u(a,Y)$ as the payoffs from action $a$ at the lower and higher parameter values, the payoffs share a common state ranking and have statewise increasing differences.} See \Cref{app:dual-choice}.

\begin{proposition}
\label{prop:dual-eq}
Suppose every $V_i$ is payoff-continuous and strictly ranks constants. The following are equivalent.
\begin{enumerate}[nosep,noitemsep]
\item\label{cond:dual-eq-i} Every game with statewise increasing differences and a common state ranking for each player\footnote{Different players may rank the states differently.} has a pure-strategy equilibrium.
\item\label{cond:dual-eq-ii} For each \(i\), there are a distortion $w_i$ and a continuous strictly increasing function $\phi_i\colon\mathbf{R}\to\mathbf{R}$ such that \(V_i(F)=\phi_i(C_{w_i}(F))\) for every finite law $F$.
\end{enumerate}
In \conditionref{cond:dual-eq-i}, it is enough to consider games for which, in every state $s$, the game with payoffs \(u_i(\cdot,s)\), \(i=1,\ldots,n\), has a unique pure-strategy equilibrium.
\end{proposition}
For sufficiency, a dual representation uses the same nonnegative weights on the ranked states at every action profile. Since, in every state, each player's payoff from a higher action rises relative to a lower action when her opponents choose higher actions, the same comparison remains true after averaging with these weights. Each player's best responses thus increase with her opponents' actions, and a pure-strategy equilibrium exists.

For necessity, suppose some player does not have a dual representation. The construction behind \Cref{rank:dual-choice} then makes her choose the higher action when another player chooses the lower action and the lower action when that player chooses the higher action. Give the other player a sure payoff that makes her choose the same action as the first player. Their best responses never coincide, so the game has no pure-strategy equilibrium. The construction still ensures that all payoff vectors share a common state ranking, that both players' payoffs have strict increasing differences in every state, and that fixing any state produces a unique pure-strategy equilibrium. See \Cref{app:dual-equilibrium}.

Next, for a finite law $F$, define the lower and upper quantiles by \(Q^-_\alpha(F)\coloneqq \inf\{x\colon F(({-}\infty,x])\ge\alpha\}\) (\(0<\alpha\le1\)) and \(Q^+_\alpha(F)\coloneqq \inf\{x\colon F(({-}\infty,x])>\alpha\}\) (\(0\le\alpha<1\)). Call any \(Q^-_\alpha\) or \(Q^+_\alpha\) in these ranges a \emph{quantile}.

\begin{theorem}
\label{rank:quantile-choice}
Suppose $V$ is payoff-continuous and strictly ranks constants. The following are equivalent.
\begin{enumerate}[nosep,noitemsep]
\item\label{cond:quantile-choice-i} For every \(u\) with a common state ranking and statewise single crossing, $B_V(t)\le_s B_V(t')$ whenever $t<t'$.
\item\label{cond:quantile-choice-ii} Some quantile $Q$ and continuous strictly increasing function $\phi\colon\mathbf{R}\to\mathbf{R}$ satisfy \(V(F)=\phi(Q(F))\) for every finite law $F$.
\end{enumerate}
\end{theorem}

The distinction from \Cref{rank:dual-choice} is that fixed nonnegative weights preserve increasing differences, but need not preserve single crossing. Since statewise increasing differences imply statewise single crossing, \conditionref{cond:quantile-choice-i} first implies the dual representation from that theorem and then forces the distortion to take only the values zero and one. If \(w(p)=\beta\in(0,1)\), consider two states. As the parameter rises, the higher action remains worse in the low state and better in the high state, but its low-state loss grows and its high-state gain shrinks. The dual evaluation can then favor the higher action at the lower parameter and the lower action at the higher parameter, contradicting \conditionref{cond:quantile-choice-i}. If \(w\) takes only the values zero and one, \(C_w\) selects one ranked payoff and, hence, is a quantile. Conversely, because the state probabilities and the common ranking of states are fixed, the chosen quantile corresponds to the same state for every action and parameter. The DM therefore compares actions using their payoffs in that state, and statewise single crossing then makes the optimal action increase with the parameter. See \Cref{app:quantile-choice}.

\begin{proposition}
\label{prop:quant-eq}
Suppose every $V_i$ is payoff-continuous and strictly ranks constants. The following are equivalent.
\begin{enumerate}[nosep,noitemsep]
\item\label{cond:quant-eq-i} Every game with statewise single crossing and a common state ranking for each player has a pure-strategy equilibrium.
\item\label{cond:quant-eq-ii} For each \(i\), some quantile $Q_i$ and continuous strictly increasing function $\phi_i\colon\mathbf{R}\to\mathbf{R}$ satisfy \(V_i(F)=\phi_i(Q_i(F))\) for every finite law $F$.
\end{enumerate}
The equivalence continues to hold if \conditionref{cond:quant-eq-i} is restricted to games that have a unique pure-strategy equilibrium in every state.
\end{proposition}

For necessity, \conditionref{cond:quant-eq-i} first forces every player's preferences to have a dual representation. Otherwise, I construct a two-player game with a common state ranking and statewise strict increasing differences but no pure-strategy equilibrium, contradicting \conditionref{cond:quant-eq-i}. Suppose player \(i\)'s distortion takes a value strictly between zero and one. I use the two-state payoffs from \Cref{rank:quantile-choice}, with another player \(j\)'s action in place of the parameter. Player \(i\) then chooses \(a=1\) when \(b=0\) and \(a=0\) when \(b=1\), while player \(j\) always chooses \(b=a\). Their best responses never coincide. Yet all payoff vectors share a common state ranking, the players' payoffs satisfy statewise single crossing, and fixing either state produces a game with a unique pure-strategy equilibrium. Hence, each distortion must take only the values zero and one, so each evaluator is a strictly increasing transformation of a quantile.

Conversely, fix a player and two comparable profiles of her opponents' actions, and treat those profiles as the parameter values in \Cref{rank:quantile-choice}. That theorem implies that her best responses increase with her opponents' actions. Since this holds for every player, the game has a pure-strategy equilibrium. See \Cref{app:quantile-equilibrium}.

Quantile evaluations have axiomatic characterizations in \citet{Chambers2007}, \citet{Rostek2010}, and \citet{FadinaLiuWang2023}. \Cref{rank:quantile-choice} and \Cref{prop:quant-eq} identify them through comparative statics and pure-strategy equilibrium existence.

\section{Independent bonuses}\label{ind:Section}

A DM chooses an action $a$ from a finite chain $A$, which yields a payoff with law $F_a$. I then add a nonnegative bonus, independent of that payoff, with law $H_a$. For $F,H\in\mathcal P_f(\mathbf{R})$, write $F*H$ for the distribution of the sum of independent draws from $F$ and $H$. The laws of the bonuses satisfy $\operatorname{supp}H_a\subseteq[0,\infty)$ and
\begin{equation}\label{ind:bonus-order} H_b\succeq_{\mathrm{FOSD}}H_a\qquad\text{whenever }b>a.\end{equation}
I ask when every such bonus increases the set of optimal actions in the strong set order:
\begin{equation}\label{ind:bonus-mcs} \operatorname*{argmax}_{a\in A}V(F_a) \ \le_s\ \operatorname*{argmax}_{a\in A}V(F_a*H_a).\end{equation}
More generally, let $T$ be a finite chain, let $F_{a,t}\in\mathcal P_f(\mathbf{R})$ for $(a,t)\in A\times T$, and require
\begin{equation}\label{ind:Sum-order} F_{b,t'}*F_{a,t} \succeq_{\mathrm{FOSD}} F_{b,t}*F_{a,t'} \qquad(b>a,\ t'>t).\end{equation}

For a finite payoff law $F$, define
\begin{equation}\label{ind:Kr} K_r(F)= \begin{cases} r^{-1}\log\displaystyle\int \mathrm{e}^{rx} dF(x),&r\ne0,\\[3pt] \displaystyle\int x dF(x),&r=0. \end{cases}\end{equation}
For a Borel probability measure $\mu$ on $\mathbf{R}$, write
\begin{equation}\label{ind:Cmu} C_\mu(F)\coloneqq\int_{\mathbf{R}}K_r(F) d\mu(r) \qquad(F\in\mathcal P_f(\mathbf{R})).\end{equation}

\begin{theorem}\label{ind:bonus}
Suppose $V$ is continuous and strictly ranks constants. The following are equivalent.
\begin{enumerate}[nosep,noitemsep]
\item\label{cond:bonus-i} \eqref{ind:bonus-mcs} holds for every finite chain $A$, every family $(F_a)_{a\in A}$, and every family of nonnegative bonus laws satisfying \eqref{ind:bonus-order}.
\item\label{cond:bonus-ii} For every pair of finite chains \(A,T\) and every family \((F_{a,t})_{(a,t)\in A\times T}\) of finite payoff laws satisfying \eqref{ind:Sum-order}, the correspondence \(t\mapsto\operatorname*{argmax}_{a\in A}V(F_{a,t})\) is increasing in the strong set order.
\item\label{cond:bonus-iii} There are a Borel probability measure $\mu$ on $\mathbf{R}$ and a continuous strictly increasing function $\phi\colon \mathbf{R}\to\mathbf{R}$ such that
\begin{equation}\label{ind:representation} V(F)=\phi(C_\mu(F)) \qquad(F\in\mathcal P_f(\mathbf{R})).\end{equation}
\end{enumerate}
\end{theorem}
The main force behind \conditionref{cond:bonus-i} \(\implies\) \conditionref{cond:bonus-iii} is that adding the same independent bonus to two actions cannot change their ranking. Assign \(F\) to the lower action and \(G\) to the higher action, and add the same nonnegative bonus \(H\) to both. \conditionref{cond:bonus-i} preserves the comparison whenever the higher action is preferred. Flipping the assignments of \(F\) and \(G\) preserves the opposite comparison as well, making it so that adding \(H\) preserves every comparison between \(F\) and \(G\). \conditionref{cond:bonus-i} also forces \(V\) to respect FOSD: start both actions from the same sure payoff and use the two ordered payoff laws as bonuses. Continuity then yields a certainty equivalent, and invariance to a common independent bonus makes it additive for independent sums. By the representation theorem of \citet{MPST2024}, it is then an average of the \(K_r\), possibly with weight on the smallest and largest payoffs in the support. Continuity excises that weight, since an arbitrarily unlikely extreme payoff moves the smallest or largest payoff, and what remains is \(C_\mu\). Unlike \Cref{core:thm-fosd}, where the common addition may depend on the original state, independence leaves the larger class of certainty equivalents \(C_\mu\).

For \conditionref{cond:bonus-iii} \(\implies\) \conditionref{cond:bonus-ii}, each \(K_r\) respects FOSD and is additive for independent sums. Hence, \eqref{ind:Sum-order} implies that \(C_\mu(F_{b,t})-C_\mu(F_{a,t})\) increases with \(t\) whenever \(b>a\). The maximizing actions therefore increase in the strong set order, and the strictly increasing transformation \(\phi\) does not change them. Finally, \conditionref{cond:bonus-ii} specializes to \conditionref{cond:bonus-i} by taking two parameter values, before and after the bonuses are added. See \Cref{app:bonus}.

I now use \citet[Proposition~5]{MPST2024}'s restriction on risk aversion to compare bonuses:
\begin{corollary}\label{ind:risk-orders}
Replace FOSD in \eqref{ind:bonus-order} by the increasing concave (convex) order. Universal validity of \eqref{ind:bonus-mcs} is equivalent to \eqref{ind:representation} with $\mu((0,\infty))=0$ ($\mu(({-}\infty,0))=0$).
\end{corollary}

Also in \Cref{app:bonus}. Now require
\begin{equation}\label{ind:game-order} F_i(b_i,a'_{-i})*F_i(a_i,a_{-i}) \succeq_{\mathrm{FOSD}} F_i(b_i,a_{-i})*F_i(a_i,a'_{-i})\end{equation}
whenever $b_i>a_i$ and $a'_{-i}\ge a_{-i}$.

\begin{proposition}\label{prop:eq}
Suppose each $V_i$ is continuous and strictly ranks constants. Every finite game satisfying \eqref{ind:game-order} has a pure-strategy equilibrium if and only if, for each player $i$, there are a Borel probability measure $\mu_i$ on $\mathbf{R}$ and a continuous strictly increasing $\phi_i$ such that \(V_i(F)=\phi_i \left(\int_{\mathbf{R}}K_r(F) d\mu_i(r)\right)\).\end{proposition}

This proposition is the game counterpart to \Cref{ind:bonus}. For sufficiency, FOSD monotonicity and additivity of \(C_{\mu_i}\) turn \eqref{ind:game-order} into increasing differences between player \(i\)'s action and her opponents' actions. Each player's best responses therefore increase, so a pure-strategy equilibrium exists.

For necessity, the role played by monotone choice in \Cref{ind:bonus} is now played by equilibrium existence. Fix player \(i\) and assign another player a sure payoff under which her unique best response is to match player \(i\)'s action. If \(V_i\) does not respect FOSD, I can make player \(i\) choose the higher action when the other player chooses the lower action and the lower action when the other player chooses the higher action, while \eqref{ind:game-order} still holds. A parallel construction works if adding the same independent risk to two payoff laws flips their ranking; in that case, \eqref{ind:game-order} holds with equality. The players' best responses never coincide. Universal equilibrium existence therefore forces FOSD and rules out reversals when the same independent risk is added to both payoff laws. As in \Cref{ind:bonus}, continuity then makes the certainty equivalent additive for independent sums, yielding the stated representation. See \Cref{app:equilibrium}.

If I require only payoff continuity and strict ranking of constants, \Cref{ind:bonus} and \Cref{prop:eq} continue to hold with the measures and integrals over $[-\infty,\infty]$, where $K_{-\infty}(F)=\min\operatorname{supp}F$ and $K_{+\infty}(F)=\max\operatorname{supp}F$. Indeed, I use the stronger continuity assumption only to rule out mass at the endpoints (see \Cref{app:representation-step}).

What if I require both \conditionref{cond:dual-choice-i} of \Cref{rank:dual-choice} and \conditionref{cond:bonus-i} of \Cref{ind:bonus}? The DM's certainty equivalent must then be positively homogeneous, respect FOSD, and be additive for independent sums. Hence, by \citet[Lemma~11]{SandomirskiyEtAl2026}, it is a convex combination of the smallest, expected, and largest payoffs. Conversely, any such combination with weights $a,b,c$, respectively, has both representations, with $w(p)=bp+c$ for $p\in(0,1)$ and $\mu=a\delta_{-\infty}+b\delta_0+c\delta_{+\infty}$. If $V$ is continuous, so is $w$ by \Cref{rank:dual-choice}. As a result, $a=c=0$ and the DM maximizes her expected payoff.

\section{Changes in dependence}\label{sec:dependence}

Let \(X=X_1\times X_2\) be a finite product of subsets of \(\mathbf{R}\). A function $\psi\colon X\to\mathbf{R}$ is \emph{supermodular} if it has increasing differences in $(x_1,x_2)$. For laws \(P,Q\) on \(X\) with the same marginals, write \(P\preceq_{\mathrm{sm}}Q\) if \(\int\psi dP\le\int\psi dQ\) for every supermodular \(\psi\).

\begin{theorem}\label{dep:main}
Suppose \(V\) is continuous and strictly ranks constants. The following are equivalent.
\begin{enumerate}[nosep,noitemsep,label=(\roman*)]
\item\label{cond:dep-main-i} For every finite action chain \(A\), finite product state space \(X\), and payoff \(u\colon A\times X\to\mathbf{R}\) such that each difference \(u(b,\cdot)-u(a,\cdot)\), \(a<b\), is increasing in each coordinate and supermodular, \(P\preceq_{\mathrm{sm}}Q\) \(\implies\) \(B_V(u,P)\le_s B_V(u,Q)\).
\item\label{cond:dep-main-ii} There is a continuous strictly increasing \(\phi\colon \mathbf{R}\to\mathbf{R}\) such that \(V(F)=\phi(\int x dF(x))\) for every \(F\in\mathcal P_f(\mathbf{R})\).
\end{enumerate}
\end{theorem}
The comparative-statics requirement first implies neutrality toward full insurance. Fix \(m\in\mathbf{R}\) and consider two actions: the lower pays \(m\) for sure, and the higher pays \(m\) plus the sum of the two coordinates of the state. Let \(U\) and \(W\) have the same distribution. Under \((U,-U)\), the two coordinates exactly offset, so both actions yield the sure payoff \(m\). Replacing \(-U\) by \(-W\) preserves both marginal distributions and is an increase in the supermodular order. Applying \conditionref{cond:dep-main-i} to this comparison and to the same comparison with the two actions reversed and $x$ replaced by $-x$ throughout implies \(V(\mathcal L(m+U-W))=V(\delta_m)\). The construction in \citet[Lemma~1]{MaccheroniEtAl2025} writes every finite law \(F\) with rational probabilities of atoms and mean \(m\) in this form. Hence, \(V(F)=V(\delta_m)\) for every such law, and continuity of \(V\) extends this equality to every finite law. Thus, \(V\) ranks payoff laws only by their means.

Conversely, if \(V\) ranks payoff laws by expected payoff, an increase in the supermodular order raises the expected payoff from a higher action relative to a lower action because this difference is supermodular. The maximizing actions therefore increase in the strong set order. See \Cref{app:depmain}.

\section{Minimax and weak betweenness}\label{mm:section}

Consider a two-player zero-sum game, where \(I\) and \(J\) are the nonempty finite sets of actions for the maximizing and minimizing players. For each \((i,j)\in I\times J\), let \(F_{ij}\in\mathcal P_f(\mathbf{R})\) be the payoff law at the action profile \((i,j)\). The maximizing player chooses \(p\in\Delta(I)\), the minimizing player chooses \(q\in\Delta(J)\), and their independent randomizations generate the payoff law \(L(p,q)=\sum_{i\in I}\sum_{j\in J}p_iq_jF_{ij}\). Both sides compare this law using the same \(V\), so that the payoffs of the zero-sum game are \(V(L(p,q))\) and \(-V(L(p,q))\).

$V$ satisfies \emph{weak betweenness} if, for every $F,G\in\mathcal P_f(\mathbf{R})$ and $\alpha\in[0,1]$,
\begin{equation}\label{mm:betweenness} \min\{V(F),V(G)\} \le V(\alpha F+(1-\alpha)G) \le \max\{V(F),V(G)\}\end{equation}

\begin{theorem}\label{mm:theorem}
For a continuous evaluator $V$, the following are equivalent.
\begin{enumerate}[nosep,noitemsep]
\item\label{cond:mm-i} Every finite matrix of payoff laws satisfies
\begin{equation}\label{mm:equality} \max_{p\in\Delta(I)}\min_{q\in\Delta(J)}V(L(p,q)) = \min_{q\in\Delta(J)}\max_{p\in\Delta(I)}V(L(p,q)).\end{equation}
\item\label{cond:mm-ii} The evaluator $V$ satisfies weak betweenness.
\end{enumerate}
When these conditions hold, every such game has a saddle point in mixed strategies.
\end{theorem}

See \Cref{mm:proofs}. The first inequality in \eqref{mm:betweenness} makes \(p\mapsto V(L(p,q))\) quasiconcave for every \(q\), while the second makes \(q\mapsto V(L(p,q))\) quasiconvex for every \(p\). Since \(\Delta(I)\) and \(\Delta(J)\) are compact and convex and \((p,q)\mapsto V(L(p,q))\) is continuous, \citet[Theorem~3.4]{Sion1958} implies \eqref{mm:equality}. The converse reveals that requiring \eqref{mm:equality} for every finite matrix implies weak betweenness.

If \(V(F)=V(G)\), weak betweenness requires \(V(\alpha F+(1-\alpha)G)=V(F)\). The betweenness axiom of \citet{Dekel1986} additionally requires \(V(F)>V(\alpha F+(1-\alpha)G)>V(G)\) whenever \(V(F)>V(G)\) and \(\alpha\in(0,1)\). In the next proposition, I show that these inequalities do not follow from weak betweenness, even when the evaluator is continuous, respects FOSD, and strictly ranks constants. Given $\kappa\in(0,1)$, define \(\ell(F)=\int(x-\kappa|x|) dF(x)\) and \(r(F)=\int(x+\kappa|x|) dF(x)\). Then:

\begin{proposition}\label{mm:flat-example}
The evaluator \(V(F)=\max\{0,\ell(F)\}+\min\{0,r(F)\}\) is continuous, respects FOSD, strictly ranks constants, and satisfies weak betweenness, but it does not satisfy the betweenness axiom of \citet{Dekel1986}.
\end{proposition}

See \Cref{mm:proofs}. My next result combines \Cref{ind:bonus} and \Cref{mm:theorem}, using the characterization in \citet[Theorem~4 \& Lemma~7]{MPST2024}.

\begin{corollary}\label{ind:mm-intersection}
Suppose \(V\) is continuous and strictly ranks constants. It satisfies \conditionref{cond:bonus-i} in \Cref{ind:bonus} and \conditionref{cond:mm-i} in \Cref{mm:theorem} if and only if
\begin{equation}\label{ind:two-parameter} V(F)=\phi\left(C_{\gamma,\eta}(F)\right), \qquad \text{where} \qquad C_{\gamma,\eta}(F) =\eta K_{-\gamma\eta}(F) +(1-\eta)K_{\gamma(1-\eta)}(F),\end{equation}
for some $\gamma\ge0$, $\eta\in[0,1]$, and continuous strictly increasing $\phi$.
\end{corollary}
Again, see \Cref{mm:proofs}. For $\gamma>0$, \(C_{\gamma,\eta}(F) = \frac1\gamma \log\frac{\int \mathrm{e}^{\gamma(1-\eta)x} dF(x)}{\int \mathrm{e}^{-\gamma\eta x} dF(x)}\); and for $\gamma=0$, it is the mean.\footnote{It is easy to see, moreover, that every such $V$ satisfies the betweenness axiom of \citet{Dekel1986}.}

The corollary combines the two preceding characterizations. The independent-bonus requirement first pins \(V\) down to a strictly increasing transformation of \(C_\mu\), while the minimax requirement imposes weak betweenness.  Within the class of monotone additive statistics, \citet[Lemma~7]{MPST2024} shows that this last restriction leaves the two-parameter family \(C_{\gamma,\eta}\) or a convex combination of the support minimum and maximum. An arbitrarily small probability of a new extreme payoff changes a support minimum or maximum, so continuity excludes the latter. Conversely, every \(C_{\gamma,\eta}\) is additive for independent sums, respects FOSD, and satisfies weak betweenness and thus satisfies both requirements.

\appendix

\section{Omitted proofs}\label{core:app-proofs}

\subsection{Auxiliary lemmata}\label{app:order}

\begin{lemma}[Theorem 4 in \citet{MilgromShannon1994}]\label{lem:choice-order}
Let \(A,T\) be finite chains and let \(W\colon A\times T\to\mathbf{R}\). If \(W\) has single crossing, then \(\arg\max_{a\in B}W(a,t)\le_s \arg\max_{a\in B}W(a,t')\) (\(t < t'\)) for every nonempty \(B\subseteq A\). Conversely, these comparisons for every nonempty $B\subseteq A$ imply single crossing.
\end{lemma}

\begin{lemma}\label{lem:finite-equilibrium}
If, for each \(i\), \(\operatorname*{argmax}_{a_i\in A_i}U_i(a_i,a_{-i}) \le_s \operatorname*{argmax}_{a_i\in A_i}U_i(a_i,b_{-i})\) whenever \(a_{-i}\le b_{-i}\), then the game has a pure-strategy equilibrium.
\end{lemma}

\begin{proof}
For each $i$, let \(\beta_i(a_{-i}) = \max\operatorname*{argmax}_{a_i\in A_i}U_i(a_i,a_{-i})\). Since \(\operatorname*{argmax}_{a_i\in A_i}U_i(a_i,a_{-i}) \le_s \operatorname*{argmax}_{a_i\in A_i}U_i(a_i,b_{-i})\), \(\beta_i(a_{-i})\le\beta_i(b_{-i})\) whenever \(a_{-i}\le b_{-i}\). Hence, $\beta(a)=(\beta_i(a_{-i}))_i$ is increasing. By \citet[Theorem~1]{Tarski1955}, $\beta$ has a fixed point $a^*$.\end{proof}

\begin{lemma}\label{lem:matching-opponent}
Consider a game in which players \(i\) and \(j\) choose \(a\in\{0,1\}\) and \(b\in\{0,1\}\) and every other player has one action. Suppose that player \(i\) strictly prefers \(a=1\) when \(b=0\) and \(a=0\) when \(b=1\), while player \(j\) strictly prefers \(b=a\). Then the game has no pure-strategy equilibrium. Player \(j\) has these preferences whenever her payoff is the sure amount \(b(2a-1)\) and \(V_j\) strictly ranks constants. That payoff does not depend on any state, has strict increasing differences in \((b,a)\), and endows player \(j\) with a unique best response to each action of player \(i\).
\end{lemma}

\begin{lemma}\label{lem:certainty-equivalent}
Suppose \(V\) is payoff-continuous, strictly ranks constants, and respects FOSD. Then, for every \(F\in\mathcal P_f(\mathbf{R})\), there is a unique \(C(F)\in[\min\operatorname{supp}F,\max\operatorname{supp}F]\) such that \(V(F)=V(\delta_{C(F)})\). The map \(C\) is payoff-continuous, respects FOSD, and satisfies \(C(\delta_c)=c\). If \(V\) is continuous, then \(C\) is continuous.
\end{lemma}
\begin{proof}
See \Cref{app:certainty-equivalent}.
\end{proof}

\begin{lemma}\label{ind:additivity-lemma}
Suppose \(V\) is payoff-continuous, strictly ranks constants, and respects FOSD, and let \(C\) be the certainty equivalent from \Cref{lem:certainty-equivalent}. If \(V(F)>V(G)\) implies \(V(F*H)\geq V(G*H)\) for every \(F,G\in\mathcal P_f(\mathbf{R})\) and every nonnegative law \(H\), then \(C(F*H)=C(F)+C(H)\) for every \(F,H\in\mathcal P_f(\mathbf{R})\).
\end{lemma}
\begin{proof}
See \Cref{app:additivity-lemma}.
\end{proof}

\begin{lemma}\label{core:lem-mlr-sign}
Let $S$ be a finite chain, and suppose $d\colon S\to\mathbf{R}$ satisfies \(d(s)\ge (>) \ 0\) \(\implies\) \(d(t)\ge (>) \ 0\) whenever $s<t$. Let $P\preceq_{\mathrm{MLR}}Q$. Then \(E_Pd\ge (>) \ 0\) \(\implies\) \(E_Q d\ge (>) \ 0\).
\end{lemma}

\begin{proof}Apply \citet[Lemma~5]{Athey2002}.
\end{proof}

\begin{lemma}\label{rank:representation-lemma}
Suppose $V$ is payoff-continuous, strictly ranks constants, and respects FOSD. Suppose that there does not exist a finite linearly ordered probability space $(S,p)$ and increasing payoff vectors $f,g,h$ such that
\begin{equation}\label{rank:reversal} V_p(g)>V_p(f),\qquad \text{\&} \qquad V_p(g+h)<V_p(f+h).\end{equation}
Then $V=\phi\circ C_w$ for a distortion $w$ and a continuous strictly increasing function $\phi$.
\end{lemma}
\begin{proof}
See \Cref{app:representation-lemma}.
\end{proof}

\begin{lemma}\label{rank:game-test}
Suppose $V$ is payoff-continuous and strictly ranks constants but cannot be written as \(V=\phi\circ C_w\), where $w$ is a distortion and $\phi\colon\mathbf{R}\to\mathbf{R}$ is continuous and strictly increasing. Let $W$ be any evaluator that strictly ranks constants. Then there is a two-player game with a common prior over finitely many states in which all payoff vectors share a common state ranking and, in every state, both players' payoffs have strict increasing differences and the game has a unique pure-strategy equilibrium. When player $1$ evaluates her payoff law by $V$ and player $2$ by $W$, the game has no pure-strategy equilibrium.
\end{lemma}
\begin{proof}
See \Cref{app:game-test}.
\end{proof}

\begin{proposition}\label{ind:representation-step}
Suppose \(C\colon\mathcal P_f(\mathbf{R})\to\mathbf{R}\) is continuous, respects FOSD, satisfies \(C(\delta_c)=c\), and is additive for independent sums. Then \(C=C_\mu\) on \(\mathcal P_f(\mathbf{R})\) for a unique Borel probability measure \(\mu\) on \(\mathbf{R}\). The formula in \eqref{ind:Cmu} also defines \(C_\mu\) on bounded payoff laws. On bounded payoff laws, \(C_\mu\) respects FOSD and satisfies \(C_\mu(F+c)=C_\mu(F)+c\).
\end{proposition}
\begin{proof}
See \Cref{app:representation-step}.
\end{proof}

\subsection{Proof of \texorpdfstring{\Cref{core:thm-fosd}}{thm}}\label[appendix]{app:thm-fosd}

\begin{proof}[Proof of \Cref{core:thm-fosd}]
Suppose \conditionref{cond:fosd-i} holds and write $\phi(c)=V(\delta_c)$.
\begin{claim}
\(\phi\) is increasing.
\end{claim}
\begin{proof}
Fix \(x<y\). Take \(A=\{a,b\}\) with \(a<b\) and \(S=\{s,s'\}\) with \(s<s'\). Let \(u(a,s)=u(a,s')=u(b,s)=x<y=u(b,s')\). Both actions are optimal under \(\delta_s\). Since \(\delta_s\preceq_{\mathrm{FOSD}}\delta_{s'}\), \conditionref{cond:fosd-i} requires \(b\) to remain optimal under \(\delta_{s'}\), so \(\phi(x)\le\phi(y)\).
\end{proof}

\begin{claim}\label{core:eq-bounds}
Every finite lottery $F$ with smallest and largest outcomes $\ell$ and $m$ satisfies \(\phi(\ell)\le V(F)\le\phi(m)\).
\end{claim}
\begin{proof}
To prove \(\phi(\ell)\le V(F)\), take \(A=\{a,b\}\) with \(a<b\) and \(S=\operatorname{supp}F\). Let \(u(a,s)=\ell\) and \(u(b,s)=s\). Since \(u(b,s)-u(a,s)=s-\ell\) is increasing in \(s\), \(u\) has increasing differences. Both actions are optimal under \(\delta_\ell\). Since \(\delta_\ell\preceq_{\mathrm{FOSD}}F\), \conditionref{cond:fosd-i} requires \(b\) to remain optimal under \(F\), so \(V(F)\ge\phi(\ell)\).

To prove \(V(F)\le\phi(m)\), instead let \(u(a,s)=m\) and \(u(b,s)=s\). Since \(u(b,s)-u(a,s)=s-m\) is increasing in \(s\), \(u\) has increasing differences. If \(V(F)>\phi(m)\), \(b\) would be uniquely optimal under \(F\), whereas both actions would be optimal under \(\delta_m\), contradicting \conditionref{cond:fosd-i} since \(F\preceq_{\mathrm{FOSD}}\delta_m\).
\end{proof}

\begin{claim}\label{core:eq-add-ranking}
Let $X,Y,H$ be real random variables on a finite probability space with atoms $j=1,\ldots,k$ and probabilities $p_j>0$. Then, \(V(\mathcal L(X))\gtreqless V(\mathcal L(Y))\) \(\iff\) \(V(\mathcal L(X+H))\gtreqless V(\mathcal L(Y+H))\).
\end{claim}
\begin{proof}
Consider a decision problem with two actions \(A=\{a,b\}\), where \(a<b\). Relabel the atoms so that $d_j=Y(j)-X(j)$ increases with $j$. On the ordered set of states $\{1,\ldots,2k\}$, define \(u(a,2j-1)=X(j)\), \(u(b,2j-1)=Y(j)\), \(u(a,2j)=X(j)+H(j)\), and \(u(b,2j)=Y(j)+H(j)\). \(u(b,s)-u(a,s)\) takes the successive values $d_1,d_1,d_2,d_2,\ldots,d_k,d_k$, so $u$ has increasing differences.

Let $P$ place mass $p_j$ on state $2j-1$, and let $Q$ place that mass on state $2j$, so $P\preceq_{\mathrm{FOSD}}Q$. Under $P$, the payoff laws from actions \(a\) and \(b\) are \(\mathcal L(X)\) and \(\mathcal L(Y)\); and under $Q$, they are \(\mathcal L(X+H)\) and \(\mathcal L(Y+H)\).

If \(V(\mathcal L(Y))\ge V(\mathcal L(X))\), action \(b\) is optimal under \(P\), so \conditionref{cond:fosd-i} requires \(b\) to remain optimal under \(Q\). Hence, \(V(\mathcal L(Y+H))\ge V(\mathcal L(X+H))\). If \(V(\mathcal L(Y))>V(\mathcal L(X))\), action \(a\) is not optimal under \(P\). If \(a\) were optimal under \(Q\), \conditionref{cond:fosd-i} would require \(a\) to be optimal under \(P\), a contradiction. Hence, \(V(\mathcal L(Y+H))>V(\mathcal L(X+H))\).

Conversely, suppose \(V(\mathcal L(Y+H))\ge(>)V(\mathcal L(X+H))\). We have shown that, for any finite random variables \(R,S,T\), \(V(\mathcal L(S))\ge(>)V(\mathcal L(R))\) \(\implies\) \(V(\mathcal L(S+T))\ge(>)V(\mathcal L(R+T))\). Taking \(R=X+H\), \(S=Y+H\), and \(T=-H\) yields \(V(\mathcal L(Y))\ge(>)V(\mathcal L(X))\).\end{proof} If $\phi(x)=\phi(y)$ for some $x<y$, \Cref{core:eq-add-ranking} implies $\phi(z)=\phi(z+y-x)$ for every $z$. Since $\phi$ is increasing, it is constant on each interval $[z,z+y-x]$, and hence on $\mathbf{R}$. Consequently, \Cref{core:eq-bounds} implies that $V$ is constant as well. Henceforth suppose $V$ is nonconstant, in which case $\phi$ is strictly increasing.

I next show that each finite lottery has a certainty equivalent. Fix $F$ and define \(c\coloneqq \sup\{r\in\mathbf{R}\colon \phi(r)\le V(F)\}\). \Cref{core:eq-bounds} makes $c$ finite. If $r<c$, there exists $r'>r$ with $\phi(r')\le V(F)$, so $\phi(r)<V(F)$ because $\phi$ is strictly increasing. If $r>c$, $\phi(r)>V(F)$. Since $\phi$ is increasing, it has a continuity point $z$. Set $t=z-c$, then apply \Cref{core:eq-add-ranking}: \(\phi(r+t)<V(F+t)\) (\(r<c\)) and \(\phi(r+t)>V(F+t)\) (\(r>c\)). As $r$ approaches $c$ from below and above, continuity of $\phi$ at $z=c+t$ makes both bounds converge to $\phi(c+t)$. Hence, $V(F+t)=\phi(c+t)$. \Cref{core:eq-add-ranking}, now applied to the addition $-t$, yields $V(F)=\phi(c)$. Strict monotonicity of $\phi$ makes $c$ unique; and denote it by $C(F)$.

\Cref{core:eq-add-ranking} implies \(V(F+t)=\phi(C(F)+t)\), so \(C(F+t)=C(F)+t\). Since \(V(\mathcal L(X))=\phi(C(\mathcal L(X)))\), \Cref{core:eq-add-ranking} also implies \(V(\mathcal L(X+H))=V(\mathcal L(C(\mathcal L(X))+H))\). Since certainty equivalents are unique,
\begin{equation}\label{core:eq-full-additivity} C(F+t)=C(F)+t, \qquad \text{\&} \qquad C(\mathcal L(X+H))=C(\mathcal L(X))+C(\mathcal L(H)),\end{equation}
where the second equality follows by setting \(F=\mathcal L(H)\) and \(t=C(\mathcal L(X))\) in the first equality. Thus, on every finite probability space, \(X\mapsto C(\mathcal L(X))\) is additive.

\Cref{core:eq-bounds} implies \(|C(\mathcal L(Z))|\le\|Z\|_\infty\) for every finite random variable \(Z\). Additivity of \(X\mapsto C(\mathcal L(X))\) implies \(C(\mathcal L(qX))=qC(\mathcal L(X))\) for every rational \(q\). Accordingly, for real \(r\) and rational \(q\), taking \(Z=(r-q)X\),
\[|C(\mathcal L(rX))-qC(\mathcal L(X))| = |C(\mathcal L((r-q)X))| \le |r-q|\|X\|_\infty.\]
Letting $q$ converge to $r$ proves $C(\mathcal L(rX))=rC(\mathcal L(X))$ for every $r\in \mathbf{R}$.

Let $\gamma(p)=C((1-p)\delta_0+p\delta_1)$. \Cref{core:eq-bounds} implies \(0\le\gamma(p)\le1\). For disjoint events $E,H$ with probabilities $p,q$, additivity of \(X\mapsto C(\mathcal L(X))\) and $\mathbf1_E+\mathbf1_H=\mathbf1_{E\cup H}$ imply $\gamma(p+q)=\gamma(p)+\gamma(q)$ whenever $p+q\le1$. If \(0\le p\le q\le1\), then \(\gamma(q)=\gamma(p)+\gamma(q-p)\ge\gamma(p)\), so \(\gamma\) is increasing. Since \(\gamma(1)=C(\delta_1)=1\), \(1=n\gamma(1/n)\) and hence \(\gamma(k/n)=k/n\) for integers $0\le k\le n$. Monotonicity of \(\gamma\) bounds $\gamma(p)$ between rational numbers converging to $p$, so $\gamma(p)=p$ for every $p\in[0,1]$.

Write a finite random variable as $X=\sum_jX(j)\mathbf1_{\{j\}}$. Additivity of \(Z\mapsto C(\mathcal L(Z))\) implies \(C(\mathcal L(X)) = \sum_j C(\mathcal L(X(j)\mathbf1_{\{j\}}))\). Since \(C(\mathcal L(rZ))=rC(\mathcal L(Z))\) (proved above for every real \(r\) and finite random variable \(Z\)), \(C(\mathcal L(X(j)\mathbf1_{\{j\}})) = X(j)C(\mathcal L(\mathbf1_{\{j\}}))\). Since \(C(\mathcal L(\mathbf1_{\{j\}}))=\gamma(p_j)=p_j\), \(C(\mathcal L(X))=\sum_jX(j)p_j=E[X]\), proving \conditionref{cond:fosd-ii}.

Conversely, if $V$ is constant, every action is optimal under both $P$ and $Q$, so \conditionref{cond:fosd-i} holds. If $V(F)=\phi(\int z dF)$ with $\phi$ strictly increasing, the actions that maximize $V(\mathcal L_P(u(a,\cdot)))$ are precisely those that maximize $E_P[u(a,s)]$, and the same holds under $Q$. For $a<b$ and $P\preceq_{\mathrm{FOSD}}Q$, increasing differences of $u$ make $s\mapsto u(b,s)-u(a,s)$ increasing. Since $P\preceq_{\mathrm{FOSD}}Q$, the expectation of this increasing function is at least as large under $Q$ as under $P$: \(E_Q[u(b,s)-u(a,s)]\ge E_P[u(b,s)-u(a,s)]\). Hence, \(E_P[u(b,s)]\ge(>)E_P[u(a,s)]\implies E_Q[u(b,s)]\ge(>)E_Q[u(a,s)]\). \Cref{lem:choice-order} then delivers \(B_V(u,P)\le_s B_V(u,Q)\), proving \conditionref{cond:fosd-i}. Finally, if $V$ is continuous, then $\delta_{c_k}\to\delta_c$ for $c_k\to c$ implies $\phi(c_k)\to\phi(c)$. Thus, $\phi$ is continuous, and strict ranking of constants excludes the case in which $V$ is constant.
\end{proof}

\subsection{Proof of \texorpdfstring{\Cref{core:thm-mlr}}{thm}}\label[appendix]{app:thm-mlr}

I first state a lemma:
\begin{lemma}\label{core:lem-mixture-no-reversal}
Suppose $V$ is continuous, strictly ranks constants, and respects FOSD. If, for every $F,G,H$ and $\alpha\in(0,1)$,
\begin{equation}\label{core:eq-no-mixture-reversal} V(F)>V(G) \qquad \implies \qquad V(\alpha F+(1-\alpha)H)\ge V(\alpha G+(1-\alpha)H),\end{equation}
then there are continuous strictly increasing functions $h\colon \mathbf{R}\to\mathbf{R}$ and $\phi\colon h(\mathbf{R})\to\mathbf{R}$ such that \(V(F)=\phi\left(\int h(z) dF(z)\right)\) for every \(F\in\mathcal P_f(\mathbf{R})\).
\end{lemma}
\begin{proof}
    See \Cref{app:lem-mixture-no-reversal}.
\end{proof}
With this in hand, I prove the theorem.
\begin{proof}[Proof of \Cref{core:thm-mlr}]
Assume \conditionref{cond:mlr-i}. I first show that $V$ respects FOSD. Otherwise, there are finite laws \(F\preceq_{\mathrm{FOSD}}G\) with \(V(F)>V(G)\). Since \(F\preceq_{\mathrm{FOSD}}G\), choose \(X\sim F\) and \(Y\sim G\) on a common finite probability space with \(X\le Y\) in every state. Payoff continuity of $V$ guarantees a sufficiently small $\varepsilon>0$ with \(V(\mathcal L(X))>V(\mathcal L(Y+\varepsilon))\).

Let \(A=\{a,b\}\) with \(a<b\). Use the atoms of this probability space as states and add one state \(s_0\) below them all. Set \(u(a,s_0)=0\) and \(u(b,s_0)=\varepsilon/2\). At every original state \(s\), set \(u(a,s)=X(s)\) and \(u(b,s)=Y(s)+\varepsilon\). Since \(u(b,s)-u(a,s)>0\) in every state, $u$ has single crossing for any ordering of the original states. Let \(P=\delta_{s_0}\), and let \(Q\) assign the original probabilities to the original states. Since \(s_0\) lies below every state in the support of \(Q\), \(P\preceq_{\mathrm{MLR}}Q\). Strict ranking of constants makes \(b\) uniquely optimal under \(P\), whereas \(V(\mathcal L(X))>V(\mathcal L(Y+\varepsilon))\) makes \(a\) uniquely optimal under \(Q\). This contradicts \conditionref{cond:mlr-i}.

Next suppose \eqref{core:eq-no-mixture-reversal} fails. Then some $F,G,H$ and $\alpha\in(0,1)$ satisfy
\[ V(F)>V(G),\qquad \text{\&} \qquad V(\alpha F+(1-\alpha)H)<V(\alpha G+(1-\alpha)H).\]
Choose \(X\sim F\) and \(Y\sim G\) on a common finite probability space, and order its states so that negative values of \(X-Y\) come first, followed by zero values and then positive values. Add states above the original states, and choose a probability \(R\) on the added states and a random variable \(Z\) with \(\mathcal L_R(Z)=H\). On the original states, set \(u(a,\cdot)=Y\) and \(u(b,\cdot)=X\); and on the added states, set \(u(a,\cdot)=Z\) and \(u(b,\cdot)=Z+\varepsilon\) (\(\varepsilon>0\)). On the original states, \(u(b,s)-u(a,s)=X(s)-Y(s)\) is negative, then zero, then positive, and on every added state \(u(b,s)-u(a,s)=\varepsilon>0\). Hence, $u$ has single crossing.

Let $P$ assign the original states their probabilities on the common probability space and assign probability zero to the added states, so that \(P\preceq_{\mathrm{MLR}}\alpha P+(1-\alpha)R\). For original states \(s<t\), \(P(s)(\alpha P+(1-\alpha)R)(t)=\alpha P(s)P(t)=P(t)(\alpha P+(1-\alpha)R)(s)\). If \(s\) is an original state and \(t\) is an added state, then \(P(s)(\alpha P+(1-\alpha)R)(t)=P(s)(1-\alpha)R(t)\ge0=P(t)(\alpha P+(1-\alpha)R)(s)\). If \(s<t\) are both added, \(P(s)=P(t)=0\), so the MLR inequality holds with equality.

The higher action \(b\) is uniquely optimal under $P$. Under $\alpha P+(1-\alpha)R$, its payoff law is $\alpha F+(1-\alpha)(H+\varepsilon)$, while the payoff law from \(a\) is $\alpha G+(1-\alpha)H$. Since \(V(\alpha F+(1-\alpha)H)<V(\alpha G+(1-\alpha)H)\), payoff continuity of \(V\) implies \(V(\alpha F+(1-\alpha)(H+\varepsilon))<V(\alpha G+(1-\alpha)H)\) for all sufficiently small $\varepsilon>0$. Hence, \(a\) is uniquely optimal under $\alpha P+(1-\alpha)R$. This again contradicts \conditionref{cond:mlr-i}. Consequently, $V$ satisfies \eqref{core:eq-no-mixture-reversal}, and \Cref{core:lem-mixture-no-reversal} implies \conditionref{cond:mlr-ii}.

Conversely, suppose \conditionref{cond:mlr-ii} holds. Fix $a<b$ and $P\preceq_{\mathrm{MLR}}Q$, and define
\[ d(s)=h(u(b,s))-h(u(a,s)).\]
Since $h$ is strictly increasing, \(d(s)\ge(>)0\) \(\iff\) \(u(b,s)\ge(>)u(a,s)\). Hence, if \(s<t\), single crossing of $u$ implies \(d(s)\ge(>)0\) \(\implies\) \(d(t)\ge(>)0\). Thus, \Cref{core:lem-mlr-sign} implies \(E_P[d]\ge(>)0\)\(\implies\) \(E_Q[d]\ge(>)0\). Equivalently, \(E_P[h(u(b,s))]\ge(>)E_P[h(u(a,s))]\)\(\implies\) \(E_Q[h(u(b,s))]\ge(>)E_Q[h(u(a,s))]\). Since $\phi$ is strictly increasing, the same implications hold for the evaluated payoffs. By \Cref{lem:choice-order}, \(B_V(u,P)\le_s B_V(u,Q)\), proving \conditionref{cond:mlr-i}.
\end{proof}

\subsection{Proof of \texorpdfstring{\Cref{core:thm-id-equilibrium}}{thm}}\label[appendix]{app:thm-id-equilibrium}

\begin{proof}[Proof of \Cref{core:thm-id-equilibrium}]
Assume \conditionref{cond:id-equilibrium-i}. Fix a player $i$ and choose another player $j$. Let players $i$ and $j$ choose $a,b\in\{0,1\}$, and let every other player have one action. Let player $j$'s payoff be $b(2a-1)$, which has strict increasing differences in $(b,a)$, and, since $V_j$ strictly ranks constants, player $j$'s unique best response to each $a$ is $b=a$.

Write $\phi_i(c)=V_i(\delta_c)$. Let $X,Y$ be random variables on a finite probability space $(S,P)$. I first show that if $X(s)<Y(s)$ for every $s$, then \(V_i(\mathcal L(X))\le V_i(\mathcal L(Y))\). Otherwise, choose \(0<\varepsilon<\min_s(Y(s)-X(s))\) and let player $i$'s payoffs be
\[\begin{array}{c|cc}
&b=0&b=1\\ \hline
a=0&0&X\\
a=1&\varepsilon&Y
\end{array}.\]
In every state $s$, \(0<\varepsilon<Y(s)-X(s)\), so player $i$'s payoffs have strict increasing differences and $a=1$ is strictly dominant. Hence, $(1,1)$ is the unique equilibrium in every state. Yet player $i$ strictly prefers $a=1$ when $b=0$ and $a=0$ when $b=1$, contradicting \conditionref{cond:id-equilibrium-i} by \Cref{lem:matching-opponent}.

Let $\ell$ and $m$ be the smallest and largest values of $X$. For every $\varepsilon>0$, \(\phi_i(\ell-\varepsilon)\le V_i(\mathcal L(X))\le\phi_i(m+\varepsilon)\). Letting $\varepsilon\downarrow0$, I obtain \(\phi_i(\ell)\le V_i(\mathcal L(X))\le\phi_i(m)\) by continuity of $\phi_i$. Since $\phi_i$ is continuous and strictly increasing, there is a unique $C(X)\in[\ell,m]$ such that \(V_i(\mathcal L(X))=\phi_i(C(X))\). In particular, $C(t)=t$ for every constant $t$.

Now let $X,H$ be random variables on a common finite probability space and write $c=C(X)$. Choose $\varepsilon>0$ so that $2\varepsilon<|X(s)-c|$ whenever $X(s)\ne c$. Consider two games in which player $i$'s payoffs are
\[\begin{array}{c|cc}
&b=0&b=1\\ \hline
a=0&c-\varepsilon&H+c-2\varepsilon\\
a=1&X&X+H
\end{array}
\qquad \text{\&} \qquad
\begin{array}{c|cc}
&b=0&b=1\\ \hline
a=0&X&X+H\\
a=1&c+\varepsilon&H+c+2\varepsilon
\end{array}.\]
In state $s$, \(u_i(1,b,s)-u_i(0,b,s)\) is $X(s)-c+(1+b)\varepsilon$ in the first game and $c-X(s)+(1+b)\varepsilon$ in the second. Both differences are strictly increasing in $b$. By the choice of $\varepsilon$, each is either strictly positive for both values of $b$ or strictly negative for both. Hence, in state $s$, player $i$ has a strictly dominant action in each game. Since player $j$ always chooses $b=a$, each game has a unique equilibrium in state $s$.

Since \(\phi_i(c-\varepsilon)<V_i(\mathcal L(X))<\phi_i(c+\varepsilon)\), player $i$ strictly prefers $a=1$ when $b=0$ in both games. Since player $j$ always chooses $b=a$, \conditionref{cond:id-equilibrium-i} requires $(1,1)$ to be an equilibrium in both games. Comparing player $i$'s certainty equivalents when $b=1$, I obtain
\[C(H+c-2\varepsilon)\le C(X+H)\le C(H+c+2\varepsilon).\]
First take $H\equiv t$. Since the two bounds are $t+c-2\varepsilon$ and $t+c+2\varepsilon$, letting $\varepsilon\downarrow0$ yields $C(X+t)=C(X)+t$. Returning to arbitrary $H$, the two bounds are now $C(H)+c-2\varepsilon$ and $C(H)+c+2\varepsilon$, so $C(X+H)=C(X)+C(H)$.

Since $C(X)$ depends only on the law of $X$ and lies between the smallest and largest values of $X$, the argument following \eqref{core:eq-full-additivity} implies $C(X)=E[X]$, proving \conditionref{cond:id-equilibrium-ii}.

Conversely, suppose \conditionref{cond:id-equilibrium-ii} holds. Write \(V_i(F)=\phi_i(\int z dF(z))\), where $\phi_i$ is strictly increasing. Hence, for every \(a_{-i}\), player $i$'s best responses are the maximizers of \(E_P[u_i(a_i,a_{-i},s)]\) over \(a_i\in A_i\). For $a_i<b_i$ and $a_{-i}\le a'_{-i}$, statewise increasing differences imply
\[ u_i(b_i,a'_{-i},s)-u_i(a_i,a'_{-i},s) \ge u_i(b_i,a_{-i},s)-u_i(a_i,a_{-i},s)\]
for every $s$. Taking expectations under $P$ yields
\[ E_P[u_i(b_i,a'_{-i},s)]-E_P[u_i(a_i,a'_{-i},s)] \ge E_P[u_i(b_i,a_{-i},s)]-E_P[u_i(a_i,a_{-i},s)].\]
Thus, player $i$'s expected payoff has increasing differences in her action and her opponents' actions. By \Cref{lem:choice-order}, applied to each pair \(a_{-i}\le a'_{-i}\), each player's best-response correspondence increases in the strong set order. \Cref{lem:finite-equilibrium} then implies that the game has a pure-strategy equilibrium.
\end{proof}

\subsection{Proof of \texorpdfstring{\Cref{prop:mlr-eq}}{thm}}\label[appendix]{app:mlr-equilibrium}
\begin{proof}[Proof of \Cref{prop:mlr-eq}]
Suppose first that, for each player $i$, \(V_i(F)=\phi_i\left(\int h_i(z) dF(z)\right)\) for every $F\in\mathcal P_f(\mathbf{R})$. Fix $i$ and $a_{-i}\le b_{-i}$. The MLR condition and \Cref{core:thm-mlr} imply
\[ B_{V_i}\left(g_i,P_i(\cdot\mid a_{-i})\right) \le_s B_{V_i}\left(g_i,P_i(\cdot\mid b_{-i})\right).\]
If instead, for each player $i$, \(V_i(F)=\phi_i\left(\int z dF(z)\right)\) for every $F\in\mathcal P_f(\mathbf{R})$, the FOSD condition and \Cref{core:thm-fosd} imply the displayed comparison. Thus, under either condition, every player's best-response correspondence increases in the strong set order, and \Cref{lem:finite-equilibrium} guarantees a pure-strategy equilibrium.

For the converse under the MLR condition, suppose some $V_i$ does not have the representation in part \conditionref{cond:mlr-eq-i}, and choose another player $j$. By Lemma~\ref{core:lem-mixture-no-reversal}, either $V_i$ does not respect FOSD or \eqref{core:eq-no-mixture-reversal} fails for $V_i$. In either case, the necessity proof of \Cref{core:thm-mlr} constructs a finite chain $S_i$, a payoff function $g_i\colon\{0,1\}\times S_i\to\mathbf{R}$ with single crossing, and probabilities $P\preceq_{\mathrm{MLR}}Q$ such that
\[ V_i\left(\mathcal L_P(g_i(1,\cdot))\right) >V_i\left(\mathcal L_P(g_i(0,\cdot))\right), \qquad \text{\&} \qquad V_i\left(\mathcal L_Q(g_i(1,\cdot))\right) <V_i\left(\mathcal L_Q(g_i(0,\cdot))\right).\]
Let players $i$ and $j$ choose $a,b\in\{0,1\}$ and set
\[ P_i(\cdot\mid b)= \begin{cases} P,&b=0,\\ Q,&b=1. \end{cases}\]
For player $j$, let $S_j=\{0,1\}$, let $g_j(b,t)=b(2t-1)$, and set $P_j(\cdot\mid a)=\delta_a$. Then $g_j$ has single crossing in $(b,t)$, and $\delta_0\preceq_{\mathrm{MLR}}\delta_1$. Let every remaining player have one action, one state, and zero payoff. The game satisfies the MLR condition. Player $i$ strictly prefers $a=1$ when $b=0$ and $a=0$ when $b=1$, while player $j$ receives the sure payoff $b(2a-1)$ and thus strictly prefers $b=a$. \Cref{lem:matching-opponent} rules out a pure-strategy equilibrium.

For the converse under the FOSD condition, suppose some $V_i$ does not have the representation in part \conditionref{cond:mlr-eq-ii}, and choose another player $j$. The necessity proof of \Cref{core:thm-id-equilibrium} constructs a finite state space $S$, probabilities $(p_s)_{s\in S}$, payoffs $v(a,b,s)$ for player $i$, and the sure payoff $b(2a-1)$ for player $j$ such that the evaluated game has no pure-strategy equilibrium. That proof also shows that player $i$'s payoffs have strict increasing differences. Hence, with \(d_t(s)\coloneqq v(1,t,s)-v(0,t,s)\), we have $d_1(s)>d_0(s)$ for every $s$.

Let $S_i=S\times\{0,1\}$, and order its elements by $d_t(s)$, breaking ties arbitrarily. Define $g_i(a,(s,t))=v(a,t,s)$. The difference between player $i$'s payoffs from $a=1$ and $a=0$ at state $(s,t)$ is $d_t(s)$, so $g_i$ has increasing differences. For each $b\in\{0,1\}$, let $P^b$ put probability $p_s$ on $(s,b)$. Since $d_1(s)>d_0(s)$, the chosen order has $(s,0)<(s,1)$ for every $s$. Hence, for every increasing $f\colon S_i\to\mathbf{R}$,
\[ E_{P^0}[f] =\sum_{s\in S}p_s f(s,0) \le \sum_{s\in S}p_s f(s,1) =E_{P^1}[f].\]
Thus, $P^0\preceq_{\mathrm{FOSD}}P^1$. Set $P_i(\cdot\mid b)=P^b$.

For player $j$, let $S_j=\{0,1\}$, let $g_j(b,t)=b(2t-1)$, and set $P_j(\cdot\mid a)=\delta_a$. Then $g_j$ has increasing differences in $(b,t)$, and $\delta_0\preceq_{\mathrm{FOSD}}\delta_1$. Let every remaining player have one action, one state, and zero payoff. The game satisfies the FOSD condition. At every profile $(a,b)$, \(\mathcal L_{P^b}\left(g_i(a,\cdot)\right) =\sum_{s\in S}p_s\delta_{v(a,b,s)}\) and player $j$ receives the sure payoff $b(2a-1)$. Thus, the new game has the same payoff laws at every action profile as the game constructed in the proof of \Cref{core:thm-id-equilibrium}, and consequently has no pure-strategy equilibrium.
\end{proof}

\subsection{Proof of \texorpdfstring{\Cref{rank:dual-choice}}{thm}}\label[appendix]{app:dual-choice}
\begin{proof}[Proof of \Cref{rank:dual-choice}]
Assume \conditionref{cond:dual-choice-i}. If \conditionref{cond:dual-choice-ii} fails, the proof of \Cref{rank:game-test} constructs a probability space $(S,p)$ and a payoff function \(u\colon\{0,1\}\times\{0,1\}\times S\to\mathbf{R}\) with a common state ranking and statewise strict increasing differences such that player $1$ uniquely chooses $a=1$ when $b=0$ and $a=0$ when $b=1$. Treating $b$ as the parameter $t$, we have \(B_V(0)=\{1\}\) and \(B_V(1)=\{0\}\), contradicting \conditionref{cond:dual-choice-i}.

Conversely, suppose \conditionref{cond:dual-choice-ii}, and let \(u\colon A\times T\times S\to\mathbf{R}\) have a common state ranking and statewise increasing differences. Order the states according to their common ranking as \(s_1<\cdots<s_m\), write \(p_k=p(s_k)\), and set \(r_k=\sum_{\ell=k}^m p_\ell\), \(r_{m+1}=0\), and \(\beta_k=w(r_k)-w(r_{k+1})\). Since $w$ is increasing, each $\beta_k$ is nonnegative, and \(\sum_{k=1}^m\beta_k=w(1)-w(0)=1\). Expanding \eqref{rank:dual} implies
\begin{equation}\label{rank:fixed-weights} C_w(\mathcal L_p(f))=\sum_{k=1}^m\beta_k f(s_k)\end{equation}
for every increasing payoff vector $f$.

Fix $a<b$ and $t<t'$. Statewise increasing differences imply \(u(b,t',s_k)-u(a,t',s_k)\ge u(b,t,s_k)-u(a,t,s_k)\) for every $k$. Multiplying these inequalities by $\beta_k\ge0$, summing over $k$, and applying \eqref{rank:fixed-weights} shows that \((a,t)\mapsto C_w(\mathcal L_p(u(a,t,\cdot)))\) has increasing differences and hence single crossing. Since $\phi$ is strictly increasing, it does not change the maximizers. \Cref{lem:choice-order} implies \(B_V(t)\le_s B_V(t')\), proving \conditionref{cond:dual-choice-i}.

Finally, suppose $V$ is continuous, and write \(F_r=(1-r)\delta_0+r\delta_1\). Then \(r\mapsto V(F_r)\) is continuous, and \(C_w(F_r)=w(r)\). Hence, \(w(r)=\phi^{-1}(V(F_r))\). Since $\phi^{-1}$ is continuous on the range of $\phi$, $w$ is continuous.

Conversely, suppose $w$ is continuous, \(F_j\to_{\mathrm w}F\), and all these laws have support in $[-M,M]$. For every law $H$ supported in $[-M,M]$, \(C_w(H) = -M+\int_{-M}^M w\left(H((t,\infty))\right)dt\). Weak convergence implies \(F_j((t,\infty))\to F((t,\infty))\) whenever $t$ is not an atom of $F$. Continuity of $w$ thus implies convergence of the integrands except at the finitely many atoms of $F$. Since \(0\le w\le1\), the dominated convergence theorem implies \(C_w(F_j)\to C_w(F)\). Continuity of $\phi$ then implies \(V(F_j)\to V(F)\), so $V$ is continuous.
\end{proof}

\subsection{\texorpdfstring{Proof of \Cref{prop:dual-eq}}{}}\label[appendix]{app:dual-equilibrium}
\begin{proof}[Proof of \Cref{prop:dual-eq}]
Assume \conditionref{cond:dual-eq-i}. If \conditionref{cond:dual-eq-ii} fails for player $i$, choose $j\ne i$. By \Cref{rank:game-test}, there is a two-player game for players $i$ and $j$ that satisfies the restrictions in \conditionref{cond:dual-eq-i} but has no pure-strategy equilibrium. Let every remaining player have one action and payoff zero. This contradicts \conditionref{cond:dual-eq-i}, so \conditionref{cond:dual-eq-ii} holds. The same construction has a unique pure-strategy equilibrium in every state, so the necessity direction remains valid when \conditionref{cond:dual-eq-i} is restricted to such games.

Conversely, suppose \conditionref{cond:dual-eq-ii}, and consider a game that satisfies the restrictions in \conditionref{cond:dual-eq-i}. Fix player $i$ and $a_{-i}\le b_{-i}$. Applying \Cref{rank:dual-choice} with $a_{-i}$ and $b_{-i}$ as the parameter values reveals that player $i$'s best-response correspondence increases in the strong set order. This holds for every player, so \Cref{lem:finite-equilibrium} implies that the game has a pure-strategy equilibrium.
\end{proof}

\subsection{Proof of \texorpdfstring{\Cref{rank:quantile-choice}}{}}\label[appendix]{app:quantile-choice}
\begin{proof}[Proof of \Cref{rank:quantile-choice}]
Assume \conditionref{cond:quantile-choice-i}. Since statewise increasing differences imply statewise single crossing, \conditionref{cond:quantile-choice-i} applies to every decision problem in \Cref{rank:dual-choice}. Hence, that theorem implies \(V=\phi\circ C_w\).

Suppose \(w(p)=\beta\in(0,1)\) for some \(p\in(0,1)\). Use two states $L<H$ with probabilities $1-p,p$, two actions $0<1$, and two parameter values $0<1$. Let action $0$ yield zero and let action $1$ yield
\[ \begin{array}{c|cc} &t=0&t=1\\ \hline L&-\beta&-2\beta\\ H&2(1-\beta)&1-\beta. \end{array}\]
Every payoff vector is increasing from $L$ to $H$. In state $L$, action $1$ is strictly worse than action $0$ at both parameter values, while in state $H$ it is strictly better at both. Thus, the payoffs have statewise single crossing.

In \eqref{rank:fixed-weights}, the weights on $L$ and $H$ are $1-\beta$ and $\beta$. Hence, the $C_w$-values of action $1$ are \(\beta(1-\beta)>0\) when $t=0$ and \(-\beta(1-\beta)<0\) when $t=1$. Action $0$ has $C_w$-value zero at both parameter values. Since $\phi$ is strictly increasing, \(B_V(0)=\{1\}\) and \(B_V(1)=\{0\}\), contradicting \conditionref{cond:quantile-choice-i}. Therefore, $w$ takes only the values zero and one.

Since $w$ is increasing, $w(0)=0$, and $w(1)=1$, either \(w(r)=\mathbf1_{\{r>\tau\}}\) for some \(0\le\tau<1\), or \(w(r)=\mathbf1_{\{r\ge\tau\}}\) for some \(0<\tau\le1\). \eqref{rank:dual} then implies \(C_w=Q^-_{1-\tau}\) in the first case and \(C_w=Q^+_{1-\tau}\) in the second. This proves \conditionref{cond:quantile-choice-ii}.

Conversely, suppose \conditionref{cond:quantile-choice-ii}, and let \(u\colon A\times T\times S\to\mathbf{R}\) have a common state ranking and statewise single crossing. Order the states according to their common ranking as \(s_1<\cdots<s_m\), and write \(p_k=p(s_k)\). If \(Q=Q^-_\alpha\), let $k$ be the least index such that \(\sum_{\ell=1}^k p_\ell\ge\alpha\). If \(Q=Q^+_\alpha\), let $k$ be the least index such that \(\sum_{\ell=1}^k p_\ell>\alpha\). The same index $k$ applies to every action and parameter, and \(Q\left(\mathcal L_p(u(a,t,\cdot))\right)=u(a,t,s_k)\). Since $\phi$ is strictly increasing, \(B_V(t)=\operatorname*{argmax}_{a\in A}u(a,t,s_k)\). Statewise single crossing and \Cref{lem:choice-order} imply \(B_V(t)\le_s B_V(t')\) whenever $t<t'$, proving \conditionref{cond:quantile-choice-i}.
\end{proof}

\subsection{Proof of \texorpdfstring{\Cref{prop:quant-eq}}{}}\label[appendix]{app:quantile-equilibrium}
\begin{proof}[Proof of \Cref{prop:quant-eq}]
Assume \conditionref{cond:quant-eq-i}. Since statewise increasing differences imply statewise single crossing, \Cref{prop:dual-eq} implies that, for each player $i$, there are a distortion $w_i$ and a continuous strictly increasing function $\phi_i$ such that \(V_i(F)=\phi_i(C_{w_i}(F))\) for every finite law $F$.

Suppose \(w_i(p)=\beta\in(0,1)\) for some player $i$ and \(p\in(0,1)\), and choose $j\ne i$. Give player $i$ the two-state payoffs from the proof of \Cref{rank:quantile-choice}, with player $j$'s action $b$ in place of the parameter $t$. Give player $j$ payoff $b(2a-1)$, and give every remaining player one action and payoff zero. This game has a common state ranking and statewise single crossing, and its unique equilibria in states $L$ and $H$ are $(0,0)$ and $(1,1)$, respectively.

The proof of \Cref{rank:quantile-choice} shows that under $V_i$, player $i$ uniquely chooses $a=1$ when $b=0$ and $a=0$ when $b=1$. Player $j$ uniquely chooses $b=a$, so \Cref{lem:matching-opponent} rules out a pure-strategy equilibrium. This contradicts \conditionref{cond:quant-eq-i}. Hence, every $w_i$ takes only the values zero and one. As shown in the proof of \Cref{rank:quantile-choice}, \(C_{w_i}=Q_i\) for some quantile $Q_i$. Therefore, \(V_i(F)=\phi_i(Q_i(F))\) for every player $i$ and finite law $F$, proving \conditionref{cond:quant-eq-ii}.

Conversely, suppose \conditionref{cond:quant-eq-ii}, and consider a game that satisfies the restrictions in \conditionref{cond:quant-eq-i}. Fix a player $i$ and \(a_{-i}\le b_{-i}\), regarding these profiles as the parameter values in \Cref{rank:quantile-choice}. That theorem implies that player $i$'s best-response correspondence increases in the strong set order. This holds for every player, so \Cref{lem:finite-equilibrium} implies that the game has a pure-strategy equilibrium.
\end{proof}

\subsection{Proof of \texorpdfstring{\Cref{ind:bonus} \& \Cref{ind:risk-orders}}{}}\label[appendix]{app:bonus}

\begin{proof}[Proof of \Cref{ind:bonus}]
Suppose \conditionref{cond:bonus-i} holds. I first show that $V$ respects FOSD. Given $F\preceq_{\mathrm{FOSD}}G$, choose $m$ below both supports. For each action in $\{0,1\}$, let both payoff laws be $\delta_m$ and give actions $0$ and $1$ the bonus laws $F-m$ and $G-m$, which are nonnegative and satisfy \eqref{ind:bonus-order}. Both actions are initially optimal. The strong set comparison requires action $1$ to remain optimal after the bonuses, so $V(F)\le V(G)$.

Write \(\phi(c)=V(\delta_c)\), and let \(C\) be the certainty equivalent from \Cref{lem:certainty-equivalent}. Fix a nonnegative law $H$. Give both actions the bonus $H$, first assigning $F$ to \(0\) and $G$ to \(1\), and then reversing the assignments. The first application of \conditionref{cond:bonus-i} prevents the set of optimal actions from decreasing; and the second prevents it from increasing. Thus, the set of optimal actions is unchanged, including when the DM is indifferent between the two actions. Equivalently,
\begin{equation}\label{ind:common-nonnegative} V(F)\gtreqless V(G) \qquad \iff \qquad V(F*H)\gtreqless V(G*H).\end{equation}
The forward implication in \eqref{ind:common-nonnegative} satisfies the hypothesis of \Cref{ind:additivity-lemma}, so \(C\) is additive for independent sums. \Cref{ind:representation-step} now implies \conditionref{cond:bonus-iii}.

Suppose \conditionref{cond:bonus-iii} holds. For each $r$, FOSD monotonicity and additivity of $K_r$ turn \eqref{ind:Sum-order} into
\[ K_r(F_{b,t'})+K_r(F_{a,t}) \ge K_r(F_{b,t})+K_r(F_{a,t'}).\]
Averaging these inequalities with respect to the probability measure $\mu$ yields
\[ C_\mu(F_{b,t'})-C_\mu(F_{a,t'}) \ge C_\mu(F_{b,t})-C_\mu(F_{a,t}).\]
Accordingly, $(a,t)\mapsto C_\mu(F_{a,t})$ has increasing differences, and by \Cref{lem:choice-order}, its maximizers increase in the strong set order. Since $\phi$ is strictly increasing, $V(F_{a,t})$ has the same maximizers, proving \conditionref{cond:bonus-ii}.

To obtain \conditionref{cond:bonus-ii} \(\implies\) \conditionref{cond:bonus-i}, take $T=\{0,1\}$, $F_{a,0}=F_a$, and $F_{a,1}=F_a*H_a$. For $b>a$, convolving $H_b\succeq_{\mathrm{FOSD}}H_a$ with the common law $F_a*F_b$ implies
\[ (F_b*H_b)*F_a\succeq_{\mathrm{FOSD}}F_b*(F_a*H_a),\]
which is \eqref{ind:Sum-order} for this choice of $T$, and so \conditionref{cond:bonus-ii} implies \eqref{ind:bonus-mcs}.\end{proof}

\begin{proof}[Proof of \Cref{ind:risk-orders}]
I prove the increasing concave case. The increasing convex case is analogous. Suppose \eqref{ind:bonus-mcs} holds whenever $H_b \succeq_{SOSD} H_a$ for every $b>a$.\footnote{Let \(\succeq_{SOSD}\) denote dominance in the increasing concave order (second-order stochastic dominance).} Since FOSD \(\implies\) SOSD, \Cref{ind:bonus} delivers \(V=\phi\circ C_\mu\).

Fix nonnegative laws $F,G$ such that $G \succeq_{SOSD} F$. Let both actions yield $\delta_0$ and assign $F$ and $G$ as the bonuses to actions $0$ and $1$. Both actions are initially optimal, so action $1$ must remain optimal. Since $\phi$ is strictly increasing, \(C_\mu(F)\le C_\mu(G)\). Translating both laws by a sufficiently large constant extends this conclusion to all finite laws. Hence, by \Cref{ind:representation-step}, \(C_\mu(F)\le\int x dF(x)\) for every bounded law $F$. Consequently, \citet[Proposition~5]{MPST2024} implies \(\mu((0,\infty))=0\).

Conversely, suppose \(\mu((0,\infty))=0\). Since $K_r$ respects SOSD for every $r\le0$, so does $C_\mu$. Hence, for $b>a$, \(H_b\succeq_{SOSD}H_a\) and additivity of \(C_\mu\) imply
\[ C_\mu(F_b*H_b)-C_\mu(F_a*H_a) \ge C_\mu(F_b)-C_\mu(F_a).\]
Thus, the certainty equivalents have increasing differences. \Cref{lem:choice-order} implies \eqref{ind:bonus-mcs}, and the strictly increasing function $\phi$ preserves the maximizing actions.
\end{proof}

\subsection{Proof of \texorpdfstring{\Cref{prop:eq}}{}}\label[appendix]{app:equilibrium}
\begin{proof}[Proof of \Cref{prop:eq}]
Suppose each \(V_i\) has the stated representation. Applying FOSD monotonicity and additivity of $C_{\mu_i}$ to \eqref{ind:game-order} produces
\[ C_{\mu_i}(F_i(b_i,a'_{-i}))-C_{\mu_i}(F_i(a_i,a'_{-i})) \ge C_{\mu_i}(F_i(b_i,a_{-i}))-C_{\mu_i}(F_i(a_i,a_{-i})).\]
Accordingly, player $i$'s certainty equivalent has increasing differences in her action and her opponents' profile. Her evaluated payoff has the same best responses because $\phi_i$ is strictly increasing. \Cref{lem:choice-order} makes those best responses increase in the strong set order, and \Cref{lem:finite-equilibrium} provides a pure-strategy equilibrium.

For necessity, fix player \(i\), choose another player \(j\), let player \(i\) choose \(a\in\{0,1\}\), let player \(j\) choose \(b\in\{0,1\}\), and let every other player have one action. Let player \(j\)'s payoff be the sure amount \(u_j(b,a)=b(2a-1)\). Since \(u_j(1,1)-u_j(0,1)=1>-1=u_j(1,0)-u_j(0,0)\), \(u_j\) has strict increasing differences in \((b,a)\), so her payoff laws satisfy \eqref{ind:game-order}. By \Cref{lem:matching-opponent}, the game has no pure-strategy equilibrium whenever player \(i\) strictly prefers \(a=1\) when \(b=0\) and \(a=0\) when \(b=1\).

Suppose \(F\succeq_{\mathrm{FOSD}}G\) but \(V_i(F)<V_i(G)\). Payoff continuity of \(V_i\) allows us to choose \(\varepsilon>0\) such that \(V_i(F+\varepsilon)<V_i(G)\). Give player \(i\) the payoff laws
\[ \begin{array}{c|cc} &b=0&b=1\\ \hline a=0&\delta_0&G\\ a=1&\delta_\varepsilon&F+\varepsilon. \end{array}\]
\eqref{ind:game-order} becomes \(F+\varepsilon\succeq_{\mathrm{FOSD}}G+\varepsilon\), which follows from the choice of \(F,G\). Strict ranking of constants makes \(a=1\) uniquely optimal at \(b=0\), whereas the choice of \(\varepsilon\) makes \(a=0\) uniquely optimal at \(b=1\). By \Cref{lem:matching-opponent}, this contradicts the assumption that every finite game satisfying \eqref{ind:game-order} has a pure-strategy equilibrium. Hence, \(V_i\) respects FOSD. Let \(C_i\) be the certainty equivalent from \Cref{lem:certainty-equivalent}.

Suppose next that some finite laws $F,G,H$ satisfy \(V_i(G)>V_i(F)\) and \(V_i(G*H)<V_i(F*H)\). Give player $i$ the payoff laws
\[ \begin{array}{c|cc} &b=0&b=1\\ \hline a=0&F&F*H\\ a=1&G&G*H. \end{array}\]
The two laws being compared in \eqref{ind:game-order} are both \(F*G*H\), so \eqref{ind:game-order} holds with equality. Player \(i\) again strictly prefers \(a=1\) at \(b=0\) and \(a=0\) at \(b=1\), and \Cref{lem:matching-opponent} rules out a pure-strategy equilibrium. Thus, it cannot be that convolution with a common law \(H\) strictly reverses a strict comparison under \(V_i\).

Hence, \(V_i\) satisfies the hypothesis of \Cref{ind:additivity-lemma}, so \(C_i\) is additive for independent sums. \Cref{ind:representation-step} then implies the stated representation for player \(i\).
\end{proof}

\subsection{Proof of \texorpdfstring{\Cref{dep:main}}{}}\label[appendix]{app:depmain}

\begin{proof}[Proof of \Cref{dep:main}]
Suppose \conditionref{cond:dep-main-ii} holds, and fix $P\preceq_{\mathrm{sm}}Q$. For every $a<b$, $x\mapsto u(b,x)-u(a,x)$ is supermodular, so
\[ E_Q[u(b,X)]-E_Q[u(a,X)]\ge E_P[u(b,X)]-E_P[u(a,X)].\]
Expected payoffs thus have increasing differences, and by \Cref{lem:choice-order}, their optimizers increase in the strong set order. The strictly increasing transformation $\phi$ preserves those actions, proving \conditionref{cond:dep-main-i}.

Conversely, suppose \conditionref{cond:dep-main-i} holds. Fix finite, identically distributed random variables $U,W$ on a common probability space, and fix $m\in\mathbf{R}$. Let $P$ be the law of $(U,-U)$ and consider actions \(0\) and \(1\) with \(u(0,x)=m\) and \(u(1,x)=m+x_1+x_2\). Both actions yield the sure payoff $m$ under $P$. Their difference $x_1+x_2$ is increasing in each coordinate and additive, so it is supermodular.

Now let $Q$ be the law of $(U,-W)$. Because $U$ and $W$ have the same distribution, $P$ and $Q$ have the same marginals. Under $P$, the second coordinate is the negative of the first, so \citet[Theorem~3.1(d)]{PuccettiWang2015} implies $P\preceq_{\mathrm{sm}}Q$. Since both actions are optimal under $P$, \conditionref{cond:dep-main-i} requires action $1$ to remain optimal under $Q$. Therefore, \(V\left(\mathcal L(m+U-W)\right)\ge V(\delta_m)\).

To obtain the reverse inequality, let $P'$ and $Q'$ be the laws of $(-U,U)$ and $(-U,W)$, use the payoffs \(\tilde{u}(0,x)=m-x_1-x_2\) and \(\tilde{u}(1,x)=m\), and follow the same steps \textit{mutatis mutandis}. As a result:
\[ V\left(\mathcal L(m+U-W)\right)=V(\delta_m). \tag{*}\label{dep:insurance-neutrality}\]

Let $F$ be a finite law that assigns rational probability to every point in its support, and let \(m=\int x\,dF(x)\). The finite-uniform construction following \citet[Lemma~1]{MaccheroniEtAl2025} yields finitely supported random variables $U,W$ such that \(U\stackrel{d}{=}W\) and \(\mathcal L(m+U-W)=F\). Hence, \eqref{dep:insurance-neutrality} implies \(V(F)=V(\delta_m)\).

For an arbitrary finite law $F$, choose laws $F_k$ on the same support that assign rational probability to every support point and satisfy \(F_k\to_{\mathrm w}F\). Writing \(m_k=\int x dF_k(x)\) and \(m=\int x dF(x)\), \(m_k\to m\), so continuity of $V$ implies \(V(F) =\lim_k V(F_k) =\lim_k V(\delta_{m_k}) =V(\delta_m)\). Finally, \(\phi(c)=V(\delta_c)\) is continuous and strictly increasing, as \conditionref{cond:dep-main-ii} requires.
\end{proof}

\subsection{Proofs of \texorpdfstring{\Cref{mm:theorem}, \Cref{mm:flat-example}, \& \Cref{ind:mm-intersection}}{}}\label[appendix]{mm:proofs}

\begin{proof}[Proof of \Cref{mm:theorem}]
Assume \conditionref{cond:mm-ii} holds. The evaluated payoff is uniformly continuous on the compact product $\Delta(I)\times\Delta(J)$. Its minimum over $q$ is therefore continuous in $p$, and its maximum over $p$ is continuous in $q$. Compactness of the strategy spaces delivers strategies $p^*,q^*$ attaining the two outer extrema. By the argument following \Cref{mm:theorem}, weak betweenness and \citet[Theorem~3.4]{Sion1958} imply \eqref{mm:equality}, which is \conditionref{cond:mm-i}. Letting $v$ be the common value, $V(L(p,q^*))\le v\le V(L(p^*,q))$ for every $p,q$. In particular, $V(L(p^*,q^*))=v$, so $(p^*,q^*)$ is a saddle point.

Now suppose \conditionref{cond:mm-i} holds but \conditionref{cond:mm-ii} fails. Replacing $V$ by $-V$ if necessary, choose finite laws $F,G$ and $t_0\in(0,1)$ such that, writing \(F_t=(1-t)F+tG\) and \(h(t)=V(F_t)\), $h(t_0)<\min\{h(0),h(1)\}$.

Since $V$ is continuous, $h$ is continuous. Choose $c$ with $h(t_0)<c<\min\{h(0),h(1)\}$, and let $(a,b)$ be the largest open interval containing $t_0$ on which $h<c$. Since $h(0),h(1)>c$, continuity of $h$ implies \(0<a<b<1\) and \(h(a)=h(b)=c> h(t)\) (\(a<t<b\)). Take \(0<\delta<\min\{a,1-b,b-a\}\) and consider
\begin{equation}\label{mm:witness} \begin{pmatrix} F_{a-\delta}&F_{a+\delta}\\ F_{b-\delta}&F_{b+\delta} \end{pmatrix}.\end{equation}
The payoff law is thus $F_{a+(b-a)p+\delta(2q-1)}$, with evaluated payoff \(h\left(a+(b-a)p+\delta(2q-1)\right)\).

Write $x=a+(b-a)p\in[a,b]$. As $q$ varies, the argument of $h$ ranges over $[x-\delta,x+\delta]$, which contains a point in $(a,b)$. The minimizing player can thus obtain a value strictly below $c$ for every $p$. Uniform continuity of $h$ on $[0,1]$ makes the minimum over $q$ a continuous function of $p$, so it attains its maximum on $[0,1]$. Since its value at every $p$ is below $c$,
\begin{equation}\label{mm:lower-gap} \max_p\min_q h\left(a+(b-a)p+\delta(2q-1)\right)<c.\end{equation}
In turn, as $p$ varies, the argument of $h$ ranges over \([a+\delta(2q-1), b+\delta(2q-1)]\). If $q\le1/2$, this interval contains $a$; and if $q\ge1/2$, it contains $b$. Since $h(a)=h(b)=c$, the maximizing player can obtain at least $c$ for every $q$, yielding
\begin{equation}\label{mm:upper-gap} \min_q\max_p h\left(a+(b-a)p+\delta(2q-1)\right)\ge c.\end{equation}
\eqref{mm:lower-gap} and \eqref{mm:upper-gap} contradict \conditionref{cond:mm-i}.
\end{proof}

\begin{proof}[Proof of \Cref{mm:flat-example}]
The functions \(x\mapsto x-\kappa|x|\) and \(x\mapsto x+\kappa|x|\) are continuous and strictly increasing. Hence, $\ell$ and $r$ are continuous and respect FOSD. Since \(x\mapsto\max\{0,x\}\) and \(x\mapsto\min\{0,x\}\) are continuous and increasing, $V$ is continuous and respects FOSD. Since \(\ell(F)\le r(F)\), \(V(F)=r(F)\) if \(r(F)<0\), \(V(F)=\ell(F)\) if \(\ell(F)>0\), and \(V(F)=0\) otherwise. In particular, \(V(\delta_x)=(1-\kappa)x\), so $V$ strictly ranks constants.

For \(z\le0\), \(\{F \colon V(F)\ge z\}=\{F \colon r(F)\ge z\}\), while for \(z>0\), \(\{F \colon V(F)\ge z\}=\{F \colon \ell(F)\ge z\}\). Similarly, for \(z<0\), \(\{F \colon V(F)\le z\}=\{F \colon r(F)\le z\}\), while for \(z\ge0\), \(\{F \colon V(F)\le z\}=\{F \colon \ell(F)\le z\}\). Since $\ell$ and $r$ are affine in probability mixtures, every upper and lower contour set of $V$ is convex. Hence, $V$ satisfies weak betweenness.

To show that strict betweenness fails, let \(F=\delta_{-1}\) and \(G=\tfrac12\delta_{-1}+\tfrac12\delta_1\). Then \(V(F)=-(1-\kappa)<0=V(G)\). For \(0<t\le\kappa\),
\[ \ell(tF+(1-t)G)=-\kappa-t<0, \qquad \text{\&} \qquad r(tF+(1-t)G)=\kappa-t\ge0.\]
Hence, \(V(tF+(1-t)G)=0=V(G)\), although \(V(F)<V(G)\) and \(t\in(0,1)\).
\end{proof}

\begin{proof}[Proof of \Cref{ind:mm-intersection}]
Suppose both requirements hold. By \Cref{ind:bonus}, \(V=\phi\circ C_\mu\), and by \Cref{mm:theorem}, $V$, and hence $C_\mu$, satisfies weak betweenness. \citet[Lemma~7]{MPST2024} implies that $C_\mu$ either has the form in \eqref{ind:two-parameter} or is a convex combination of the support minimum and maximum. The second possibility is incompatible with the absence of mass at $-\infty$ and $+\infty$ established in \Cref{ind:representation-step}. Hence, \eqref{ind:two-parameter} holds. Conversely, each $C_{\gamma,\eta}$ is additive for independent sums and respects FOSD, and \citet[Theorem~4]{MPST2024} implies that it satisfies weak betweenness. Since $\phi$ is strictly increasing, \(V=\phi\circ C_{\gamma,\eta}\) has the same maximizing actions and also satisfies weak betweenness. \Cref{ind:bonus,mm:theorem} thus imply both requirements.
\end{proof}

\bibliography{ics}

\newpage

\section{Supplement.}

\subsection{Proof of \texorpdfstring{\Cref{lem:certainty-equivalent}}{}}\label[appendix]{app:certainty-equivalent}
\begin{proof}[Proof of \Cref{lem:certainty-equivalent}]
Write \(\phi(c)=V(\delta_c)\). Payoff continuity of \(V\) makes \(\phi\) continuous, and strict ranking of constants makes \(\phi\) strictly increasing. If \(\ell\) and \(m\) are the smallest and largest outcomes of \(F\), FOSD implies \(\phi(\ell)\leq V(F)\leq\phi(m)\). The intermediate value theorem and strict monotonicity of \(\phi\) therefore imply that there is a unique \(C(F)\in[\ell,m]\) such that \(V(F)=\phi(C(F))\). The inverse of \(\phi\) is continuous and increasing on its range. Hence, \(C=\phi^{-1}\circ V\) is payoff-continuous and respects FOSD, and \(C(\delta_c)=c\). If \(V\) is continuous, \(C=\phi^{-1}\circ V\) also implies that \(C\) is continuous.
\end{proof}

\subsection{Proof of \texorpdfstring{\Cref{ind:additivity-lemma}}{}}\label[appendix]{app:additivity-lemma}

\begin{proof}
Fix \(F\) and a nonnegative law \(H\), and write \(c=C(F)\). For every \(\varepsilon>0\), \(V(\delta_{c-\varepsilon})<V(F)<V(\delta_{c+\varepsilon})\). Applying the assumed implication to these comparisons yields \(V(H+c-\varepsilon)\leq V(F*H)\leq V(H+c+\varepsilon)\). Payoff continuity of \(V\) implies \(V(F*H)=V(H+c)\), so uniqueness of certainty equivalents implies \(C(F*H)=C(H+C(F))\). Taking \(H=\delta_t\) shows that \(C(F+t)=C(F)+t\) for \(t\geq0\). For \(t<0\), apply this identity to the law \(F+t\) and the positive translation \(-t\). Hence, \(C(F+t)=C(F)+t\) for every \(t\in\mathbf{R}\). Therefore, if \(H\) is nonnegative, \(C(F*H)=C(H+C(F))=C(F)+C(H)\). For an arbitrary finite law \(H\), choose \(k\) such that \(H+k\) is nonnegative. Then \(C(F*H)+k=C(F*(H+k))=C(F)+C(H+k)=C(F)+C(H)+k\), which proves \(C(F*H)=C(F)+C(H)\).
\end{proof}

\subsection{Proof of \texorpdfstring{\Cref{rank:representation-lemma}}{}}\label[appendix]{app:representation-lemma}
\begin{proof}[Proof of \Cref{rank:representation-lemma}]
Let \(C\) be the certainty equivalent from \Cref{lem:certainty-equivalent}, and write \(\phi(c)=V(\delta_c)\). Payoff continuity and strict ranking of constants make \(\phi\) continuous and strictly increasing. Fix increasing payoff vectors $f,h$ on the same linearly ordered probability space, and set $c=C(\mathcal L_p(f))$. For every $\varepsilon>0$, strict ranking of constants delivers $V_p(c-\varepsilon)<V_p(f)<V_p(c+\varepsilon)$. The assumed absence of \eqref{rank:reversal} then implies
\[ V_p(c-\varepsilon+h)\le V_p(f+h) \le V_p(c+\varepsilon+h).\]
Taking $\varepsilon\downarrow0$, payoff continuity of $V$ makes both bounds converge to $V_p(c+h)$. Hence, \(V_p(f+h)=V_p(c+h)\), and strict monotonicity of $\phi$ implies
\begin{equation}\label{rank:ce-replacement} C\left(\mathcal L_p(f+h)\right) =C\left(\mathcal L_p(c+h)\right).\end{equation}
Setting $h\equiv d$ implies \(C(F+d)=C(F)+d\). Plugging this into \eqref{rank:ce-replacement} produces
\begin{equation}\label{rank:comonotonic-additivity} C\left(\mathcal L_p(f+h)\right) =C\left(\mathcal L_p(f)\right)+C\left(\mathcal L_p(h)\right)\end{equation}
whenever $f$ and $h$ are increasing on the same chain of states. Repeated application of \eqref{rank:comonotonic-additivity} implies \(C(\mathcal L_p(mf))=mC(\mathcal L_p(f))\) for every positive integer $m$, which, applied to $f/n$ for a strictly positive integer $n$, yields \(C(\mathcal L_p(f/n))=C(\mathcal L_p(f))/n\), and hence \(C(\mathcal L_p(qf))=qC(\mathcal L_p(f))\) for every strictly positive rational $q$. This also holds at $q=0$, and at every \(q \geq 0\) via payoff continuity of $C$.

I now derive the representation of \citet[Theorem and Remark~5]{Schmeidler1986} on finite probability spaces. For $r\in[0,1]$, define $w(r)=C((1-r)\delta_0+r\delta_1)$. FOSD-monotonicity of $C$ makes $w$ increasing, and $C(\delta_0)=0$, $C(\delta_1)=1$ deliver its values at endpoints. For any increasing payoff vector $f$ with distinct values $z_1<\cdots<z_m$, write \(f=z_1+\sum_{k=2}^m(z_k-z_{k-1})\mathbf1_{\{f\ge z_k\}}\). Since $f$ is increasing, so is each \(\mathbf1_{\{f\ge z_k\}}\). Thus, \eqref{rank:comonotonic-additivity}, \(C(\mathcal L_p(qf))=qC(\mathcal L_p(f))\) for $q\ge0$, and $C(F+d)=C(F)+d$ produce
\[ C(\mathcal L_p(f)) =z_1+\sum_{k=2}^m(z_k-z_{k-1})w\left(p(f\ge z_k)\right) =C_w(\mathcal L_p(f)).\]
Every finite law is the law of such an increasing vector. The definition of $w$ uses only Bernoulli laws, so the same $w$ works on every finite probability space. Hence $V=\phi\circ C_w$.
\end{proof}

\subsection{Proof of \texorpdfstring{\Cref{rank:game-test}}{}}\label[appendix]{app:game-test}
\begin{proof}[Proof of \Cref{rank:game-test}]
Let players $1$ and $2$ choose $a,b\in\{0,1\}$ and let player $2$'s payoff be $b(2a-1)$, independent of the state. This payoff has strict increasing differences in $(b,a)$, and, since $W$ strictly ranks constants, player $2$'s unique best response is $b=a$.

First suppose that $V$ violates FOSD monotonicity. Choose $F\preceq_{\mathrm{FOSD}}G$ with $V(F)>V(G)$. Since $F\preceq_{\mathrm{FOSD}}G$, choose increasing payoff vectors $f,g$ on a common finite linearly ordered probability space $(S,p)$ such that \(\mathcal L_p(f)=F\), \(\mathcal L_p(g)=G\), and \(f\le g\). Hence, \(V_p(f)>V_p(g)\).

Payoff continuity of $V$ allows us to choose $\varepsilon,\delta>0$ such that \(V_p(f)>V_p(g+\varepsilon+\delta)\). Let player $1$'s payoffs be
\[ \begin{array}{c|cc} &b=0&b=1\\ \hline a=0&0&f\\ a=1&\varepsilon&g+\varepsilon+\delta. \end{array}\]
When $b=0$, strict ranking of constants makes $a=1$ uniquely optimal. When $b=1$, \(V_p(f)>V_p(g+\varepsilon+\delta)\), so $a=0$ is uniquely optimal. Thus, player $1$'s unique best response is $a=1-b$, while player $2$'s unique best response is $b=a$. \Cref{lem:matching-opponent} rules out a pure-strategy equilibrium.

In state $s$, player $1$'s gain from choosing $a=1$ rather than $a=0$ is $\varepsilon$ when $b=0$ and $g(s)-f(s)+\varepsilon+\delta$ when $b=1$. Since \(g(s)-f(s)+\varepsilon+\delta>\varepsilon>0\), player $1$'s payoff has strict increasing differences, and $a=1$ is strictly dominant in every state. Since player $2$'s unique best response to $a$ is $b=a$, the unique equilibrium in every state is $(1,1)$. Player $1$'s payoff vectors $0$, $\varepsilon$, $f$, and $g+\varepsilon+\delta$ are increasing on $S$, while player $2$'s payoff vectors are constant in the state. Thus, all payoff vectors share a common state ranking.

Now suppose that $V$ respects FOSD. Since $V$ cannot be written as \(V=\phi\circ C_w\), \Cref{rank:representation-lemma} implies that there are a finite linearly ordered probability space $(S,p)$ and increasing payoff vectors $f,g,h$ satisfying \(V_p(g)>V_p(f)\) and \(V_p(g+h)<V_p(f+h)\). Set $d=g-f$. Payoff continuity of $V$ allows us to choose $\varepsilon>0$ such that
\[ V_p(g+\varepsilon)>V_p(f),\qquad V_p(g+h+2\varepsilon)<V_p(f+h),\qquad \text{\&} \qquad 2\varepsilon<\min_{d(s)\ne0}|d(s)|.\]
Let player $1$'s payoffs be
\[ \begin{array}{c|cc} &b=0&b=1\\ \hline a=0&f&f+h\\ a=1&g+\varepsilon&g+h+2\varepsilon. \end{array}\]
When $b=0$, player $1$ compares \(V_p(g+\varepsilon)\) with \(V_p(f)\), so \(V_p(g+\varepsilon)>V_p(f)\) makes $a=1$ uniquely optimal. When $b=1$, she compares \(V_p(g+h+2\varepsilon)\) with \(V_p(f+h)\), so \(V_p(g+h+2\varepsilon)<V_p(f+h)\) makes $a=0$ uniquely optimal. Thus, player $1$'s unique best response is $a=1-b$, while player $2$'s unique best response is $b=a$. \Cref{lem:matching-opponent} rules out a pure-strategy equilibrium.

In state $s$, player $1$'s gain from choosing $a=1$ rather than $a=0$ is $d(s)+\varepsilon$ when $b=0$ and $d(s)+2\varepsilon$ when $b=1$. If $d(s)<0$, both gains are negative by the choice of $\varepsilon$; and if $d(s)\ge0$, both are positive. Hence, $a=0$ is strictly dominant in state $s$ when $d(s)<0$, while $a=1$ is strictly dominant when $d(s)\ge0$. Moreover, \(d(s)+2\varepsilon>d(s)+\varepsilon\), so player $1$'s payoff has strict increasing differences in $(a,b)$. Since player $2$'s unique best response to $a$ is $b=a$, the unique equilibrium in state $s$ is $(0,0)$ when $d(s)<0$ and $(1,1)$ when $d(s)\ge0$.

Because $f$, $g$, and $h$ are increasing on $S$, player $1$'s payoff vectors $f$, $f+h$, $g+\varepsilon$, and $g+h+2\varepsilon$ are increasing on $S$. Player $2$'s payoff vectors are constant in the state. Thus, all payoff vectors share a common state ranking.
\end{proof}

\subsection{Proof of \texorpdfstring{\Cref{ind:representation-step}}{}}\label[appendix]{app:representation-step}
\begin{proof}[Proof of \Cref{ind:representation-step}]
By \citet[Theorem~1]{MPST2024}, in the form established for finite lotteries by \citet[Lemmas~2-3]{SandomirskiyEtAl2026}, there is a Borel probability measure \(\mu\) on \([-\infty,\infty]\) such that \(C(F)=\int K_r(F)d\mu(r)\), where \(K_{-\infty}(F)=\min\operatorname{supp}F\) and \(K_{+\infty}(F)=\max\operatorname{supp}F\). The measure is unique by \citet[Lemma~5]{MPST2024}: as noted there, the uniqueness proof requires this equality only for nonnegative integer-valued random variables and consequently applies on \(\mathcal P_f(\mathbf{R})\). It remains to show that \(\mu\) does not assign mass to either endpoint.

Let \(F_\varepsilon=(1-\varepsilon)\delta_0+\varepsilon\delta_1\). For every finite \(r\), \(K_r(F_\varepsilon)\to0\) as \(\varepsilon\downarrow0\); also, \(K_{-\infty}(F_\varepsilon)=0\) and \(K_{+\infty}(F_\varepsilon)=1\). The pointwise limit of \(r\mapsto K_r(F_\varepsilon)\) therefore equals one at \(+\infty\) and zero elsewhere. Since \(0\leq K_r(F_\varepsilon)\leq1\) for every \(r\in[-\infty,\infty]\), we appeal to the dominated convergence theorem to deduce \(C(F_\varepsilon)\rightarrow\mu(\{+\infty\})\). Since \(F_\varepsilon\to\delta_0\), continuity of \(C\) also implies \(C(F_\varepsilon)\to C(\delta_0)=0\), and so \(\mu(\{+\infty\})=0\). Mirroring this argument, \(\mu(\{-\infty\})=0\). Thus, \(\mu\) is a probability measure on \(\mathbf{R}\). Uniqueness follows from the uniqueness of the measure on \([-\infty,\infty]\).

For a bounded payoff law $F$, \(K_r(F)\) is continuous in $r$ and lies between the infimum and supremum of the support of $F$, so the formula in \eqref{ind:Cmu} also defines \(C_\mu\) on bounded payoff laws. Each \(K_r\) respects FOSD and satisfies \(K_r(F+c)=K_r(F)+c\). If \(F\preceq_{\mathrm{FOSD}}G\), then \(K_r(F)\le K_r(G)\) for every \(r\), so \(C_\mu(F)\le C_\mu(G)\). Likewise, \(K_r(F+c)=K_r(F)+c\) for every \(r\) implies \(C_\mu(F+c)=C_\mu(F)+c\).\end{proof}

\subsection{Proof of \texorpdfstring{\Cref{core:lem-mixture-no-reversal}}{}}\label[appendix]{app:lem-mixture-no-reversal}
\begin{proof}[Proof of \Cref{core:lem-mixture-no-reversal}]
Let \(C\) be the certainty equivalent from \Cref{lem:certainty-equivalent}, and write \(c=C(F)\). Fix \(H\) and \(\alpha\in(0,1)\). Since \(V(\delta_{c-\varepsilon})<V(F)<V(\delta_{c+\varepsilon})\), \eqref{core:eq-no-mixture-reversal} implies, for every \(\varepsilon>0\),
\[ V(\alpha\delta_{c-\varepsilon}+(1-\alpha)H) \le V(\alpha F+(1-\alpha)H) \le V(\alpha\delta_{c+\varepsilon}+(1-\alpha)H).\]
Since $\alpha$ and $H$ are fixed, letting $\varepsilon\downarrow0$ and appealing to payoff continuity of $V$ yields
\begin{equation}\label{core:eq-certainty-substitution} V(\alpha F+(1-\alpha)H) =V(\alpha\delta_c+(1-\alpha)H).\end{equation}
If $V(F)=V(G)$, uniqueness of the certainty equivalent implies $C(F)=C(G)$. Hence, for every \(H\) and \(\alpha\in(0,1)\), \eqref{core:eq-certainty-substitution} implies
\[V(\alpha F+(1-\alpha)H) =V(\alpha\delta_{C(F)}+(1-\alpha)H) =V(\alpha\delta_{C(G)}+(1-\alpha)H) =V(\alpha G+(1-\alpha)H).\]

The preference relation represented by $V$ is complete and transitive. For fixed $F,G$, continuity of $V$ makes $\alpha\mapsto V(\alpha F+(1-\alpha)G)$ continuous. Together with preservation of indifference under common mixtures, these are the hypotheses of \citet[Theorem~8]{HersteinMilnor1953}. Their theorem proffers an affine utility $U$ on $\mathcal P_f(\mathbf{R})$ representing the same preference relation. Set $h(x)=U(\delta_x)$. Since \(U\) is affine and \(h(x)=U(\delta_x)\), \(U(F)=\int h dF\), and strict ranking of constants makes $h$ strictly increasing.

Every finite law $F$ is indifferent to its certainty equivalent $c$, so the representation by $U$ implies $\int h dF=h(c)$. In particular, for every $x,y\in\mathbf{R}$ and $\alpha\in[0,1]$, $\alpha h(x)+(1-\alpha)h(y) \in h(\mathbf{R})$. Hence, $h(\mathbf{R})$ is an interval. A jump of the strictly increasing function $h$ would leave a gap in this interval, so $h$ is continuous. Its inverse is continuous and increasing on $h(\mathbf{R})$. Thus, $\phi(t)=V(\delta_{h^{-1}(t)})$ is continuous and strictly increasing, and $V(F)=\phi(\int h dF)$ for every finite lottery.
\end{proof}
\end{document}